\documentclass[lettersize,journal]{IEEEtran}

\usepackage{amsmath,amsfonts}
\usepackage{algorithmic}
\usepackage{algorithm}
\usepackage{array}
\usepackage[caption=false,font=footnotesize]{subfig}
\usepackage{textcomp}
\usepackage{stfloats}
\usepackage{url}
\usepackage{verbatim}
\usepackage{graphicx}
\usepackage{cite}

\usepackage{pifont}
\usepackage{multirow}
\usepackage{threeparttable}
\usepackage{makecell}
\usepackage{tabularx}
\usepackage{array}
\usepackage{booktabs}
\usepackage{amssymb}
\usepackage{xcolor}

\DeclareRobustCommand{\rev}[1]{\textcolor{black}{#1}}
\begin{document}

\title{MixTom: Observability-Guided Non-Intrusive Identification of Malicious Nodes in Mixnets}

\author{Chao~Wu and Tian~Song%
	\thanks{
    Chao Wu and Tian Song are with the Beijing Institute of Technology, Beijing 100081, China.
		(e-mail: \{wuchao, songtian\}@bit.edu.cn)}%
}

\markboth{xxxxxxxx,~Vol.~xx, No.~x}%
{Shell \MakeLowercase{\textit{et al.}}: A Sample Article Using IEEEtran.cls for IEEE Journals}

\IEEEpubid{0000--0000/00\$00.00~\copyright~2026 IEEE}

\maketitle

\begin{abstract}

While mixnets conceal communication relationships, the same anonymity mechanisms also hinder the attribution of malicious forwarding behaviors. Existing detection approaches often trade off protocol non-intrusiveness against attribution accuracy, while non-intrusive methods lack principled probing-path construction and robust inference across heterogeneous attacks. This paper presents MixTom, a non-intrusive framework for identifying malicious nodes based on cross-path observations. MixTom first characterizes the observability of layered mixnets and derives the maximum information obtainable from path-level measurements. Based on this analysis, it develops a Minimal Information-Preserving Strategy that constructs an efficient probing set with limited overhead. MixTom further introduces Adaptive Node- and Link-Level Inference, which quantifies forwarding performance using transmission success rates at different granularities, evaluates the inferred performance against a common attack-independent threshold, and adaptively performs node- or link-level attribution without attack-specific parameter tuning. Experiments under multiple individual and mixed attacks show that MixTom improves the detection rate by 10--40 percentage points over the state-of-the-art non-intrusive baseline. Additional experiments confirm its robustness to benign network noise, demonstrate the advantage of the proposed probing strategy over random probing, and show that the adaptive inference framework remains effective even when probing paths are randomly selected.
\end{abstract}


\section{Introduction}

\IEEEPARstart{T}{he} mixnet~\cite{mixnet} is a representative anonymous communication architecture adopted by systems such as Loopix and Nym~\cite{loopix,NymWhitepaper}. By combining layered routing with packet mixing and cover traffic, mixnets conceal communication relationships and provide strong resistance to traffic-analysis attacks~\cite{cherubin2022online,yuan2024hswf,kim2024poster,bahramali2023realistic}. However, the same mechanisms that protect communication anonymity also obscure the behavior of intermediate mix nodes.

Malicious mix nodes can exploit this limited observability to undermine anonymity with a low risk of exposure. For example, they may selectively drop packets to trigger route reselection and increase the probability that users traverse adversarial paths, or manipulate traffic behavior to facilitate correlation attacks by global observers~\cite{kwon2019towards,mathewson2004practical,nguyen2003breaking,wikstrom2003five,StealthyTT}. Although packet modification can generally be detected through cryptographic protection mechanisms such as Sphinx~\cite{Sphinx}, malicious packet dropping is more difficult to identify because dropping does not leave explicit evidence at intermediate mixes~\cite{ref2}.

Identifying malicious nodes requires attributing observed path anomalies to the individual mix nodes, or \emph{mixes}, responsible for them. Several existing methods~\cite{kwon2017atom,khazaei2012mix, leibowitz2019no,jakobsson2002making} achieve high precision in identifying malicious nodes by introducing additional node-side evidence, such as secure hop-by-hop acknowledgments, forwarding records, or comparisons of task completion. These mechanisms typically require modifications to node workflows, cryptographic authentication of additional messages, or publicly verifiable procedures~\cite{ref6}. Such protocol- or node-side modifications increase deployment complexity and may require additional security validation in real-world environments, since deployment conditions can introduce risks beyond those captured by theoretical analysis, thereby limiting their applicability to existing deployments.


\IEEEpubidadjcol

To avoid these deployment costs, non-intrusive approaches~\cite{creepdeath,9900221} attempt to identify malicious nodes without modifying existing mix nodes or protocols. These methods infer node behaviors from end-to-end probing results, but still face two limitations. First, because each valid path in a layered mixnet selects one mix from each layer, path-level observations exhibit inherent structural dependencies. Existing approaches lack a systematic characterization of how probing paths should be constructed under this structure to preserve sufficient information for node-level attribution. In practice, probing is often coupled with paths already used by clients, which may limit localization capability and expose shared routing information to path-based inference attacks~\cite{weisenseel2025last}. Second, given such limited path-level evidence, existing non-intrusive mixnet detectors often rely on prior assumptions or predefined decision rules to attribute observed anomalies to individual nodes. These assumptions may not hold across different attack behaviors and can even be exploited by adversaries to shift suspicion toward honest nodes~\cite{leibowitz2019no,chiu2021stealthy}. Consequently, existing non-intrusive approaches still lack a systematic framework that jointly provides principled probing-path construction and reliable fine-grained attribution.

Addressing these limitations raises two fundamental technical challenges. First, how much independent information can be extracted from path-level observations in a layered mixnet, and how can this information be preserved using a minimal set of probing paths? Existing end-to-end tomography studies mainly focus on general network topologies and benign failures~\cite{ma2014inferring,peng2017detector}, whose assumptions do not directly apply to the constrained layered routing structure and adversarial setting of mixnets. Second, how can heterogeneous malicious behaviors be reliably attributed from path-level observations without relying on attack-specific assumptions or carefully tuned parameters? Attacks with different granularities and intensities can induce different cross-path observation patterns, making a fixed inference rule difficult to apply consistently~\cite{chiu2021stealthy}.

To address these challenges, we propose MixTom, a non-intrusive malicious-node detection framework based on cross-path observations. MixTom first characterizes the observability of layered mixnets and constructs a minimum information-preserving probing set based on the derived theoretical bound. It then employs \textit{Adaptive Node- and Link-Level Inference} (ANLI), which adaptively performs node- or link-level attribution according to the observed path behaviors. MixTom operates over multiple manager-controlled probing rounds without modifying existing mix nodes or protocols, making it compatible with existing layered mixnet architectures.

This paper makes the following contributions:

$\bullet$ We characterize the fundamental observability of node-level inference in layered mixnets. Through rank analysis, we derive the maximum information obtainable from path-level observations and the minimum probing requirement for preserving all linearly observable node-level information. Based on this result, we develop the \emph{Minimal Information-Preserving Strategy} (MIS) for efficient probing-path construction.

$\bullet$ We develop \textit{Adaptive Node- and Link-Level Inference} (ANLI) for heterogeneous malicious behaviors. ANLI quantifies forwarding performance at different granularities using the transmission success rate (TSR) and adaptively performs node- or link-level attribution according to cross-path observations. The inferred TSRs can be directly evaluated against a common attack-independent performance threshold, enabling fine-grained attribution without attack-specific parameter tuning.

$\bullet$ We conduct extensive evaluations across multiple attack patterns, attack intensities, and network conditions. MixTom consistently achieves higher detection rates and lower false positives than the state-of-the-art non-intrusive baseline, while robustness and ablation experiments further validate the effectiveness of MIS and ANLI.


\section{Background and Related Work}

This section first introduces stratified mixnets and then reviews related work on protocol-integrated accountability, probe-based non-intrusive detection in mixnets, and end-to-end measurement and failure localization in general networks.

\subsection{Stratified Mixnets}

A mixnet~\cite{mixnet} provides anonymous communication by forwarding layered-encrypted messages through a sequence of mixes. Each mix processes only the information required for its own forwarding step and relays the packet to the next hop, thereby reducing the linkability between senders and receivers. In a stratified mixnet~\cite{waksman1968permutation}, mixes are organized into multiple layers, and each communication path traverses one mix from
each layer. Existing systems employ either batch-based mixing or continuous-time mixing mechanisms; this work focuses on stratified continuous mixnets, such as Loopix~\cite{loopix} and Nym~\cite{NymWhitepaper}.

Continuous mixnets such as Loopix employ cover traffic and loop messages to obscure communication patterns and monitor network behavior. A loop message originates from a sender, traverses a selected mix path, and eventually returns to the sender, allowing its delivery outcome to be observed.

\subsection{Related Work}

\textbf{Protocol-integrated accountability.}
These approaches require mix nodes to provide additional evidence about packet processing or forwarding. Randomized partial checking (RPC)~\cite{jakobsson2002making,kusters2014formal} verifies randomly selected input-output relations, while systems such as Trellis~\cite{ref2} incorporate cryptographic accountability mechanisms to identify protocol deviations. Although such mechanisms can provide strong evidence for attribution, they generally require additional node-side functionality and increase protocol and deployment complexity.

\textbf{Probe-based non-intrusive detection.}
Probe-based approaches detect forwarding anomalies using controlled messages without requiring packet-level proofs from existing mixes. Loopix~\cite{loopix} uses loop messages to monitor path disruptions, while other approaches~\cite{creepdeath,9900221} derive node reputation from probe delivery outcomes. SMRT~\cite{9900221} is a representative non-intrusive malicious-node detection method that probes alternative paths and updates node reputation after abnormal deliveries. It assumes that malicious nodes accumulate reputation penalties faster than benign nodes. However, neither the relative degradation rate nor the resulting reputation gap is explicitly characterized, so the distinction between malicious and benign nodes may become ambiguous under different attack behaviors. Since SMRT has the closest observation and deployment model to MixTom, it is selected as the primary quantitative baseline in our evaluation.

\textbf{Hybrid and verifiable designs.}
Several systems combine controlled messages with explicit verification. Miranda~\cite{leibowitz2019no} uses loop messages together with forwarding receipts and isolation procedures, while Atom~\cite{kwon2017atom} and other  verifiable mixnets ~\cite{boyen2020verifiable,khazaei2012mix} employ cryptographic verification or trap messages to detect malicious behavior. These designs provide stronger evidence but typically require additional cryptographic operations, node-side records, or protocol modifications. Probing mechanisms coupled with communication paths may also expose shared routing information to path-based inference attacks ~\cite{weisenseel2025last}.

\textbf{General End-to-End Tomography.}
Beyond mixnets, prior studies have extensively investigated identifiability from end-to-end measurements in general networks~\cite{ma2014inferring,ma2016network,peng2017detector}. These studies provide conditions for uniquely identifying link metrics or localizing a bounded number of node failures under assumptions on network topology, monitor placement, and probing mechanisms. For example, existing failure-localization analyses commonly characterize identifiability under a prescribed bound on the number of simultaneous failures. Such formulations do not directly apply to layered mixnets, where every valid probing path must traverse exactly one mix from each layer, introducing inherent dependencies among path observations. Moreover, conventional tomography models are commonly developed for benign failures, whereas adversarial nodes may deliberately manipulate forwarding behaviors to evade localization or shift the inferred anomaly to other components~\cite{chiu2021stealthy}. These differences motivate a mixnet-specific characterization of probing observability and malicious-behavior attribution.

\section{System and Threat Model}

This section introduces the architecture of MixTom and defines its threat model, attack model, and design goals.

\begin{figure*}[t]
    \centering
    \includegraphics[width=\textwidth]{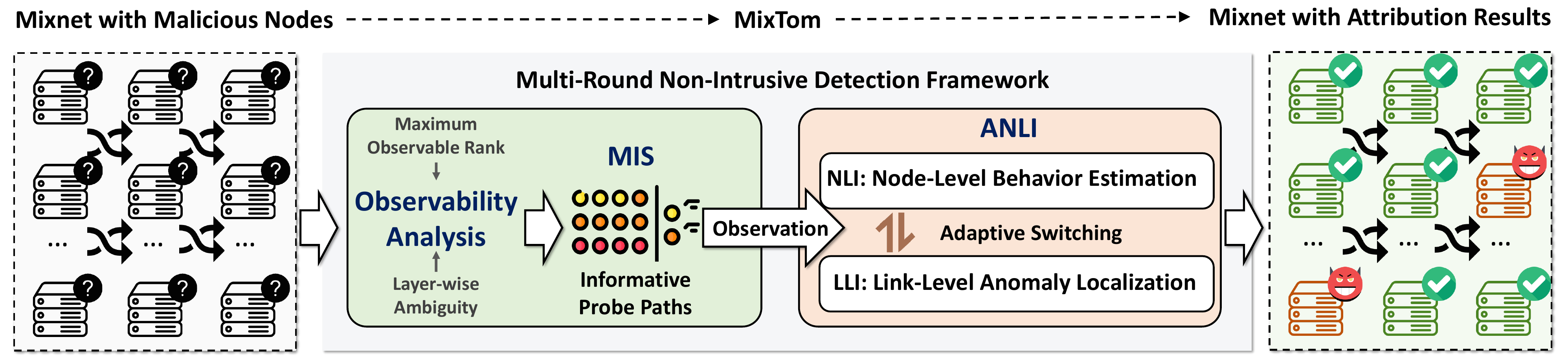}
    \caption{Overview of MixTom with observability-guided probing and adaptive node- and link-level inference.}
    \label{fig:flow}
\end{figure*}

\subsection{MixTom Architecture}

MixTom adopts a manager-controlled probing architecture for stratified mixnets. The network manager determines the probing paths, while probing senders under its control transmit probes along the specified paths and report their delivery outcomes. Each pair of adjacent mixes on a probing path forms a \emph{link}. MixTom can replace a subset of existing cover messages with probing messages, avoiding an increase in the overall traffic volume. Since detection is based on packet counting and offline inference at the manager, MixTom imposes no explicit additional computation on individual mix nodes. In particular, mixes are not required to generate or upload forwarding logs, receipts, proofs, or other auxiliary security information.

MixTom operates over multiple probing rounds. As illustrated in Fig.~\ref{fig:flow}, in each round, the manager first constructs an informative set of probing paths using the MIS mechanism described in Section~\ref{MIS}. Probing packets are then transmitted along these paths, and their delivery outcomes are collected as path-level observations. Unlike protocol-integrated approaches that require per-packet verification or the generation of additional accountability evidence, further attribution is triggered only when the observed path performance indicates substantial packet loss. Based on these observations, MixTom applies the ANLI framework described in Section~\ref{AIPR}, which adaptively switches between \textit{Node-Level Inference} (NLI) and \textit{Link-Level Inference} (LLI) to localize anomalous forwarding behaviors. This probing-and-inference process is repeated across rounds to progressively refine the detection results.

\subsection{Threat Model} \label{threatmodel}

MixTom aims to accurately attribute abnormal packet-dropping behaviors to the responsible mix nodes based on path-level observations. An adversary may compromise a subset of network entities and attempt to degrade communication while evading detection or shifting suspicion  toward benign nodes.  MixTom makes attribution decisions from aggregated observations collected over multiple probing     rounds. The threat model relies on the following assumptions.

\textbf{Manager and probing clients.}
The network manager and manager-controlled probing clients are trusted. The manager constructs probing paths, collects probing outcomes, and performs the subsequent inference. The identities of probing clients are known only to the manager and are not explicitly disclosed to mix nodes.

\textbf{Adversarially controlled entities.}
The adversary may compromise a subset of mix nodes and gateways. Compromised mixes may drop packets, target traffic according to adjacent nodes or links, and coordinate their forwarding behavior with other compromised mixes. Colluding mixes may exchange locally observed information and cryptographic keys. Compromised gateways are assumed to remain forwarding-compliant but may disclose locally observable information, such as associations between clients
and transmitted packets. This assumption is motivated by prior work~\cite{11624358}, which shows that packet-dropping behavior at gateways can be readily detected.

\textbf{Honest mixes.}
Honest mixes follow the prescribed forwarding protocol and do not intentionally manipulate packet forwarding. They can be further divided into \emph{reliable} and \emph{unreliable} mixes. Reliable mixes consistently provide normal forwarding performance, whereas unreliable mixes may experience benign packet loss due to transient failures, limited resources, or network instability. Although such losses are not adversarial, unreliable mixes still exhibit degraded forwarding performance and are therefore included in the set of nodes that MixTom aims to identify. The adversary cannot directly manipulate the forwarding behavior of honest mixes.

\textbf{Underlying security mechanisms.}
The cryptographic primitives and packet-processing mechanisms of the underlying mixnet are assumed to remain secure. In particular, the adversary cannot break the cryptographic protection of Sphinx packets. Probing packets use the same packet format and forwarding procedure as ordinary mixnet traffic; therefore, no explicit packet-level identifier revealing a MixTom probe is available to compromised mixes.

\textbf{Detection scope.}
MixTom focuses on identifying nodes that exhibit abnormal packet-dropping behavior, regardless of whether such degradation is caused by malicious manipulation or benign unreliability. For adversarial nodes, the primary target is active packet-dropping behavior. Purely passive adversaries that only observe traffic without affecting forwarding performance are outside the detection scope. Likewise, a compromised node that behaves normally throughout the observation period is indistinguishable from a reliable honest node based solely on path-level delivery observations.

\subsection{Attack Model}\label{attackModel}

Malicious nodes may exhibit different packet-dropping behaviors depending on whether dropping is applied globally, selectively to specific neighbors, or coordinated among multiple nodes. To capture these behaviors at different granularities, we classify the attacks considered in this work into four representative patterns. We use a \textit{link} to denote the forwarding relationship between a mix and one of its adjacent mixes.

\paragraph{Node-Level Attack}
This pattern models node-wide performance degradation and can represent both benign instability, such as insufficient computational or network resources, and non-selective malicious dropping.

\paragraph{Malicious Cascade Attack}
This pattern captures a coordinated DoS-style behavior in which malicious nodes preserve traffic exchanged among colluding nodes while discarding packets involving benign nodes. When all nodes along a path are malicious, they form a \textit{fully malicious path}, on which traffic can be forwarded normally to conceal the malicious behavior.

\paragraph{Link-Targeted Attack}
A malicious node selectively drops packets associated with specific neighboring nodes, referred to as \textit{victim nodes}, while forwarding packets associated with other neighbors normally. Compared with the malicious cascade attack, this behavior is more selective and can be configured with different drop rates and target ranges, allowing the adversary to trade attack impact for stealthiness.

\paragraph{Collusion Attack}
Multiple malicious nodes collaboratively target the same victim node by dropping packets originating from or destined for that victim. Their effects accumulate in end-to-end observations and may therefore make the victim appear substantially less reliable than any individual attacker. For example, if two malicious nodes each drop 10\% of the packets associated with the same benign victim, their combined effect can produce an apparent loss rate of approximately 20\%, thereby increasing the potential for misleading attribution.

\subsection{Design Goals} \label{GOM}

Based on the system architecture, threat model, and attack model described above, MixTom is designed to satisfy the following four goals.

\textbf{G1: Non-intrusiveness.}
MixTom should identify malicious forwarding behaviors without modifying existing mix nodes or the underlying mixnet protocol. This makes the detection mechanism compatible with existing layered mixnet architectures without  introducing additional protocol complexity or expanding the attack surface~\cite{chao2024systematic}. This goal is supported by the manager-controlled probing architecture

\textbf{G2: Efficient observability.}
MixTom should obtain sufficient path-level information for node-level inference with limited probing overhead. In particular, probing paths should be systematically constructed to preserve the available observable information rather than relying on redundant or arbitrary path selection.

\textbf{G3: Fine-grained attribution.}
MixTom should localize anomalous forwarding behaviors rather than merely detect abnormal end-to-end paths. The inference should support both node-level and link-specific behaviors, enabling the identification of diverse attack patterns.

\textbf{G4: Attack adaptability.}
MixTom should remain effective under heterogeneous malicious behaviors with different attack granularities and intensities. The inference process should adapt to the observed path behaviors without relying on attack-specific assumptions or carefully tuned parameters.

\section{Observability Analysis and Probing Strategy} \label{MIS}

To achieve Goal G2, the MIS is introduced to construct probing paths that preserve sufficient observable information with limited probing overhead, and its theoretical rationale is formally established.

\subsection{Observation Model}

This part formalizes the path-level observation model of MixTom and defines the inference problem for identifying anomalous forwarding behaviors from these observations.

Consider an $L$-layer mixnet containing $N$ mix nodes, where each valid probing path traverses exactly one node from each layer. Let $\mathbb{P}=\{\mathcal{P}_1,\mathcal{P}_2,\ldots,\mathcal{P}_n\}$ denote the set of selected probing paths, and let $Q=\mathrm{Matrix}(\mathbb{P})\in\{0,1\}^{n\times N}$ denote the corresponding path-node incidence matrix. Specifically, $Q_{ij}=1$ if node $\mathcal{N}_j$ is included in path $\mathcal{P}_i$, and $Q_{ij}=0$ otherwise.

For each probing path $\mathcal{P}_i$, the manager dispatches $F_i$ probing packets and records the number of successfully returned packets $R_i$. The measured \emph{Transmission Success Rate} (TSR) of the path is therefore defined as
\begin{equation}
mS_i^{\mathrm{path}}=\frac{R_i}{F_i},
\label{eq:measured_tsr}
\end{equation}
where the prefix $m$ denotes a measured value. Let $S_j^{\mathrm{node}}$ denote the true TSR of node $\mathcal{N}_j$.
Assuming independent forwarding losses, the true TSR of path $\mathcal{P}_i$ is given by
\begin{equation}
S_i^{\mathrm{path}}
=
\prod_{j:Q_{ij}=1} S_j^{\mathrm{node}}.
\label{eq:path_tsr}
\end{equation}

As shown in Equation~\ref{eq:path_tsr}, the relationship between path-level and node-level TSRs is multiplicative. Taking the logarithm of both sides yields
\begin{equation}
\log\left(S_i^{\mathrm{path}}\right)
=
\sum_{j:Q_{ij}=1}
\log\left(S_j^{\mathrm{node}}\right).
\label{eq:log_tsr}
\end{equation}

By defining $x_j=\log\left(S_j^{\mathrm{node}}\right)$,
$y_i=\log\left(S_i^{\mathrm{path}}\right),
\label{eq:xy_definition}
$
the path-node relationship can be expressed in matrix form as
\begin{equation}
\mathbf{y}=Q\mathbf{x},
\label{eq:tomography_model}
\end{equation}
where $\mathbf{x}$ represents the node-level quantities to be inferred and $\mathbf{y}$ represents the corresponding path-level observations. In practice, the real path TSR is estimated using the measured TSR in Equation~\ref{eq:measured_tsr}, whereas the following observability analysis considers the ideal error-free model in Equation~\ref{eq:tomography_model}.

The objective of MixTom is to localize anomalous forwarding behaviors at different granularities. NLI identifies nodes whose estimated TSRs fall below the acceptable threshold $\mathbb{T}_{\mathrm{sr}}$. When the observed path behaviors cannot be sufficiently explained at the node level, ANLI activates LLI to further attribute the degradation to specific links. Accordingly, MixTom reports anomalous behaviors at either the node or link level according to the inference result.

\subsection{Identifiability Conditions}

This part characterizes the conditions required for node-level identifiability under the error-free observation model in Equation~\ref{eq:tomography_model}. The selected probing paths determine the path-node matrix $Q$, whose rank represents the number of independent constraints provided by path-level observations. Due to the layered routing structure of mixnets, however, path observations alone cannot provide $N$ independent constraints. Accordingly, the analysis first characterizes the maximum observable rank of $Q$ and then determines the additional constraints required to eliminate the remaining ambiguity.

\textbf{Theorem-1}: To uniquely determine the performance of every node under the error-free tomography model, the following two conditions must be satisfied:
\begin{enumerate}
    \item[\textbf{C1.}] The probing-path matrix $Q$ has rank
    $\mathbb{R}=N+1-L$.

    \item[\textbf{C2.}] The true performance values of $L-1$
    reference nodes located in $L-1$ distinct layers are known to the
    manager.
\end{enumerate}

This theorem establishes the theoretical basis for G2 and motivates the MIS construction. The proof of Theorem-1 consists of two parts:
\begin{enumerate}
    \item \textbf{Maximum observable rank.}
    It is shown that, under Condition~1, $\mathbb{R}=N-L+1$ is the maximum rank attainable by a path matrix in a layered mixnet. Therefore, $N-L+1$ appropriately selected probing paths are sufficient to preserve all linearly observable information available from path-level measurements. Additional probing paths cannot increase  the maximum rank, but may provide redundant observations that improve estimation stability.

    \item \textbf{Elimination of the remaining ambiguity.}
    It is shown that knowing the true performance values of $L-1$ reference nodes located in $L-1$ distinct layers provides the  additional independent constraints required to eliminate the remaining $L-1$ degrees of freedom, thereby making the node-level performance solution unique.
\end{enumerate}

\subsection{Maximum Observable Rank}
Condition \textbf{C1} is established by showing that, regardless of how the probing paths are selected, path-level observations can provide at most $N-L+1$ independent constraints on the $N$ node-level variables.

\textbf{Theorem-2}: Let $Q_{\mathrm{all}}$ denote the path-node incidence matrix containing all valid paths in an $L$-layer network with $N$ nodes.
Then
\begin{equation}
    \operatorname{rank}(Q_{\mathrm{all}})
    = N-L+1.
    \label{eq:max_rank}
\end{equation}

\textit{Proof of Theorem-2}: For each layer $l$, define $\mathbf{u}_l\in\{0,1\}^N$ as its node-indicator vector, whose $i$-th entry is
\begin{equation}
(\mathbf{u}_l)_i =
\begin{cases}
1, & \mathcal{N}_i \in \mathcal{V}_l,\\
0, & \text{otherwise},
\end{cases}
\end{equation}
where $\mathcal{V}_l$ denotes the set of nodes in layer $l$. Since every valid probing path traverses exactly one node in each layer, the inner product between any row of $Q_{\mathrm{all}}$ and $\mathbf{u}_l$ is equal to one. Therefore,
\begin{equation}
Q_{\mathrm{all}}\mathbf{u}_l=\mathbf{1},
\qquad l=1,\ldots,L.
\end{equation} Therefore, for each $l=1,\ldots,L-1$,
\begin{equation}
    Q_{\mathrm{all}}
    (\mathbf{u}_l-\mathbf{u}_L)
    = \mathbf{0}.
\end{equation} For convenience, define
\begin{equation}
\mathbf{U}_l=\mathbf{u}_l-\mathbf{u}_L,
\qquad l=1,\ldots,L-1.
\end{equation}
The vectors $\mathbf{U}_1,\mathbf{U}_2,\ldots,\mathbf{U}_{L-1}$ are linearly independent because each $\mathbf{U}_l$ contains a unique nonzero region corresponding to layer $l$, while all other $\mathbf{U}_{l'}$, $l'\neq l$, are zero in that region.

Importantly, these vectors depend only on the layered path structure and are independent of the observed TSRs, attack behaviors, or measurement outcomes. Therefore, the corresponding null-space ambiguity is an inherent structural property of the layered mixnet rather than a consequence of a particular attack or observation. Hence,
\begin{equation}
    \dim \mathcal{N}(Q_{\mathrm{all}})
    \geq L-1,
\end{equation}
where $\mathcal{N}(Q_{\mathrm{all}})$ denotes the null space of $Q_{\mathrm{all}}$, and $\dim\mathcal{N}(Q_{\mathrm{all}})$ denotes its dimension, i.e., the number of linearly independent directions that are mapped to zero by $Q_{\mathrm{all}}$. By the \textit{rank-nullity theorem},
\begin{equation}
    \operatorname{rank}(Q_{\mathrm{all}})
    \leq N-\dim\mathcal{N}(Q_{\mathrm{all}})
    = N-L+1.
    \label{eq:rank_upper_bound}
\end{equation}

To show that the upper bound is achievable, it suffices to construct $N-L+1$ linearly independent valid paths. Let $N_l$ denote the number of nodes in layer $l$, select one reference node $\mathcal{N}_0^l$ from each layer and construct a baseline path $ \mathcal{P}_0=(\mathcal{N}_0^1,\mathcal{N}_0^2,\ldots,\mathcal{N}_0^L)$. For every non-reference node $N_j^l$ in layer $l$, construct one additional path by replacing only $N_0^l$ in $p_0$ with $N_j^l$,
while keeping all other nodes unchanged. Therefore, each additional path can be expressed as
\begin{equation}
\mathcal{P}_{j}^{l}
=
(\mathcal{N}_0^1,\ldots,\mathcal{N}_0^{l-1},
\mathcal{N}_j^l,
\mathcal{N}_0^{l+1},\ldots,\mathcal{N}_0^L),
\end{equation}
where $j=1,\ldots,N_l-1$ indexes the non-reference nodes in layer $l$. The total number of constructed paths is
\[
1+\sum_{l=1}^{L}(n_l-1)
= N-L+1.
\]

Under the above path-selection strategy, each newly constructed path introduces at least one unique node position that does not appear in any other newly constructed path. Therefore, the resulting path vectors are linearly independent, demonstrating that the upper bound is achievable.

\subsection{Elimination of the remaining ambiguity}

Condition \textbf{C2} is then established by Theorem-3, which shows that known performance values of reference nodes from $L-1$ distinct layers eliminate the remaining $L-1$ layer-wise ambiguities. Consequently, the augmented system corresponding to Equation~\ref{eq:tomography_model} has full column rank and admits a unique solution.

\textbf{Theorem-3}:
When the selected probing paths achieve the maximum attainable rank, the remaining $L-1$ degrees of freedom correspond to layer-wise ambiguities rather than node-wise ambiguities.

\textit{Proof of Theorem-3:} Since $\operatorname{rank}(Q)=N-L+1$, the null space of $Q$ has dimension $L-1$. As $Q$ preserves the full rank attainable by all valid paths, it has the same null-space structure as $Q_{\mathrm{all}}$.

By definition of the null space, for any $\mathbf{z}\in\ker(Q_{\mathrm{all}})$, every valid path
\[
\mathcal{P}_I=
\{\mathcal{N}_I^1,\mathcal{N}_I^2,\ldots,
\mathcal{N}_I^l,\ldots,\mathcal{N}_I^L\}
\]
has a corresponding row vector $\mathbf{q}_{p_I}$ in
$Q_{\mathrm{all}}$ satisfying
\begin{equation}
    \mathbf{q}_{p_I}\mathbf{z}
    =
    z_{\mathcal{N}_I^1}
    +z_{\mathcal{N}_I^2}
    +\cdots
    +z_{\mathcal{N}_I^l}
    +\cdots
    +z_{\mathcal{N}_I^L}
    =0,
\end{equation} where $\ker(Q_{\mathrm{all}})$ denotes the null space of $Q_{\mathrm{all}}$, i.e.,
\[
\ker(Q_{\mathrm{all}})
=
\{\mathbf{z}\in\mathbb{R}^{N}
\mid
Q_{\mathrm{all}}\mathbf{z}=\mathbf{0}\}.
\] Consider another valid path that differs from $\mathcal{P}_I$ only in the selected node of layer $l$:
$
\mathcal{P}_J=
\{\mathcal{N}_I^1,\mathcal{N}_I^2,\dots,
\mathcal{N}_J^l,\dots,\mathcal{N}_I^L\}.
$
Similarly,
\begin{equation}
    \mathbf{q}_{p_J}\mathbf{z}
    =
    z_{\mathcal{N}_I^1}
    +z_{\mathcal{N}_I^2}
    +\cdots
    +z_{\mathcal{N}_J^l}
    +\cdots
    +z_{\mathcal{N}_I^L}
    =0.
\end{equation}

Subtracting the above two equations gives
\begin{equation}
    z_{\mathcal{N}_I^l}
    =
    z_{\mathcal{N}_J^l}.
\end{equation}
Since $\mathcal{N}_I^l$ and $\mathcal{N}_J^l$ can be any two nodes in layer $l$, all entries of $\mathbf{z}$ corresponding to nodes in the same layer are identical. Therefore, for each layer $l$, there exists a constant $z_l$ such that
\begin{equation}
    z_{\mathcal{N}_i}
    =
    z_{\mathcal{N}_j}
    =
    z_l,
    \qquad
    \forall\, \mathcal{N}_i,\mathcal{N}_j\in\mathcal{V}_l.
\end{equation}
The same argument applies to all $L$ layers, indicating that the remaining ambiguity is layer-wise rather than node-wise.

If $z_l=0$ for all layers, no layer-wise degree of freedom remains. Fixing the performance of one reference node in a layer forces the  corresponding layer-wise offset $z_l$ to zero. Therefore, providing known performance values for reference nodes in $L-1$ distinct layers fixes $L-1$ layer-wise offsets. Since $\sum_{l=1}^{L} z_l=0$, the offset of the remaining layer must also be zero. Hence, all $z_l=0$, and the n ull space is reduced to $\{\mathbf{0}\}$, yielding a unique solution.

\subsection{Minimal Information-Preserving Strategy}

MIS primarily focuses on satisfying the rank condition in \textbf{C1}, without requiring the manager to provide the reference-node information in \textbf{C2}. In this way, MIS preserves the maximum amount of node-level information obtainable from path-level observations while remaining practical to deploy.

In addition to the rank requirement, MIS considers the stability of the selected probing set. Real-world measurements inevitably contain sampling errors and benign network fluctuations, which may amplify estimation errors when the probing matrix is poorly conditioned. Therefore, when constructing probing paths, MIS attempts to balance the number of times each node appears across the selected paths. Such a balanced construction improves the numerical conditioning of the
probing system and reduces its sensitivity to measurement perturbations. Although measurement errors are not explicitly incorporated into the theoretical identifiability analysis, improving the numerical stability of the probing matrix enhances the robustness of tomography-based   estimation in practice~\cite{erroramplified}.

\section{Adaptive Fine-Grained Inference} \label{AIPR}

This section presents how MixTom identifies malicious nodes using the proposed ANLI framework. To achieve Goal G3, MixTom first develops NLI and LLI to infer anomalous forwarding behaviors at the node and link levels, respectively. Building upon these two inference mechanisms, ANLI further achieves G4 by adaptively switching between NLI and LLI according to the observed path behaviors.

The inference pipeline of MixTom is summarized in Algorithm~\ref{alg:MainLoop}. Following the probing paths constructed by MIS in Section~\ref{MIS}, ANLI first performs NLI to estimate node-level behaviors and then evaluates whether the observed path behaviors can be sufficiently explained by the node-level model. When necessary, LLI is activated for finer-grained link-level attribution. The three components are detailed in the following subsections. During inference, measurement uncertainty and  network noise inevitably introduce deviations into the observations. The prefix $m$ denotes a measured TSR, whereas $c$ denotes the corresponding TSR estimated by MixTom.

\begin{algorithm}[t]
	\caption{Pipeline of ANLI}
	\label{alg:MainLoop}
	\begin{algorithmic}[1]
		\STATE \textbf{Input:} Network topology $G$, rank bound $\mathbb{R}$, TSR threshold $\mathbb{T}_{\text{sr}}$, history $h$
		\STATE \textbf{Parameters:} Initial threshold $T_{\text{malicious}}$, maximum threshold $T_{\max}$

		\WHILE{not all nodes in $G$ are reliable}

		\STATE $Q \gets \textsc{MIS}(\mathbb{R}, G)$; $mS^{\text{path}} \gets \textsc{Probing}(\mathbb{P}, h)$
		\STATE $cS^{\text{node}} \gets \textsc{NLI}(Q, mS^{\text{path}})$

\STATE $flag \gets \textbf{False};\quad T_{\text{malicious}} \gets T_{\text{malicious}}^{init}$
\WHILE{$T_{\text{malicious}} \le T_{\max}$ and no suspected node-level attack nodes}
\IF{\textsc{SwitchToLLI}($cS^{\text{node}}, mS^{\text{path}}, T_{\text{malicious}}$)}
\STATE $flag \gets \textbf{True}$; \textbf{break}
\ENDIF
\STATE Increase $T_{\text{malicious}}$
\ENDWHILE

		\IF{\textbf{not} $flag$}
		\STATE \textsc{RemoveNodeLevelAttackNodes}($cS^{\text{node}}, \mathbb{T}_{\text{sr}}, h$)
		\ELSE
		        \STATE $cS^{\text{node}} \gets \textsc{LLI}(Q, mS^{\text{path}})$

\STATE Reconstruct $cS^{\text{path}}_i \gets
\prod_{j\in\mathbb{N}_i} cS^{\text{node}}_j$ for all $i\in\mathbb{P}$
\STATE $\mathrm{sus} \gets
\{i\in\mathbb{P}\mid
cS^{\text{path}}_i>mS^{\text{path}}_i
\land cS^{\text{path}}_i>\mathbb{T}_{\mathrm{sr}}\}$

		\STATE $mp \gets \textsc{AdditionalProbing}(\text{sus})$
		\STATE \textsc{RemoveMaliciousPairs}($mp$)
		\ENDIF

		\ENDWHILE
	\end{algorithmic}
\end{algorithm}

\subsection{Identification of Node-level Attacks } \label{IMA}
MixTom first performs NLI, which employs the widely used least-squares method to solve Equation~\ref{eq:tomography_model} and estimate the node-level TSRs, as shown in Line~5 of Algorithm~\ref{alg:MainLoop}. NLI minimizes the residual loss of the equation system and returns an optimal least-squares solution. Since MIS provides sufficient rank and identifiability, the obtained solution reliably approximates the underlying node-level TSRs. In detail, the least squares method is implemented as a gradient-based iterative algorithm, where the values of unknown variables, specifically, the TSRs of mixes in MixTom, are updated at each iteration based on the previous estimates and the corresponding gradients. The iterations terminate when the change in loss becomes negligible across successive steps.

In NLI, the loss function is defined in Equation~\ref{eq:least_squares_loss}, where \( Q \) is the probing path matrix, \( cS^{\text{node}} \) is the vector of unknown TSRs of the nodes, and \( mS^{\text{path}}\) is the observed TSRs of the probing paths. The objective is to estimate the optimal \( cS^{\text{node}} \) that minimizes the discrepancy between the computed TSRs of paths \( \exp (Q \cdot \log(cS^{\text{node}})) \) and measured TSRs \( mS^{\text{path}} \).

\begin{align}
	\mathbf{r}
	&= \left\| \exp\left(Q \cdot \log(cS^{\text{node}})\right) - mS^{\text{path}} \right\|_2^2 \notag \\
	&= \sum_{i \in \mathbb{P}} \left( \exp\left( \left(Q \cdot \log(cS^{\text{node}})\right)_i \right) - mS_i^{\text{path}} \right)^2
	\label{eq:least_squares_loss}
\end{align}

Moreover, considering that measurement errors are inevitable, MixTom reports a node as suspicious if its TSR falls below the threshold \( \mathbb{T}_{sr} \) for three  rounds (Line 14).  In addition, a series of probing process optimizations, including adaptive probing frequency,  key-link memorization, and link selection strategies, are described in detail in Section~\ref{codess}.

\subsection{Impact of Link-Grained Attacks on the NLI Algorithm} \label{ILA}

Link-targeted attacks can lead to false positives in NLI because NLI assigns each node a single TSR to represent its overall forwarding behavior across neighboring links. When an attacker selectively drops packets only on specific links, this node-level representation can no longer capture the heterogeneous forwarding behavior, causing the resulting anomalies to be incorrectly attributed to other nodes.

\begin{figure}[t]
	\centering
	\includegraphics[width=\columnwidth]{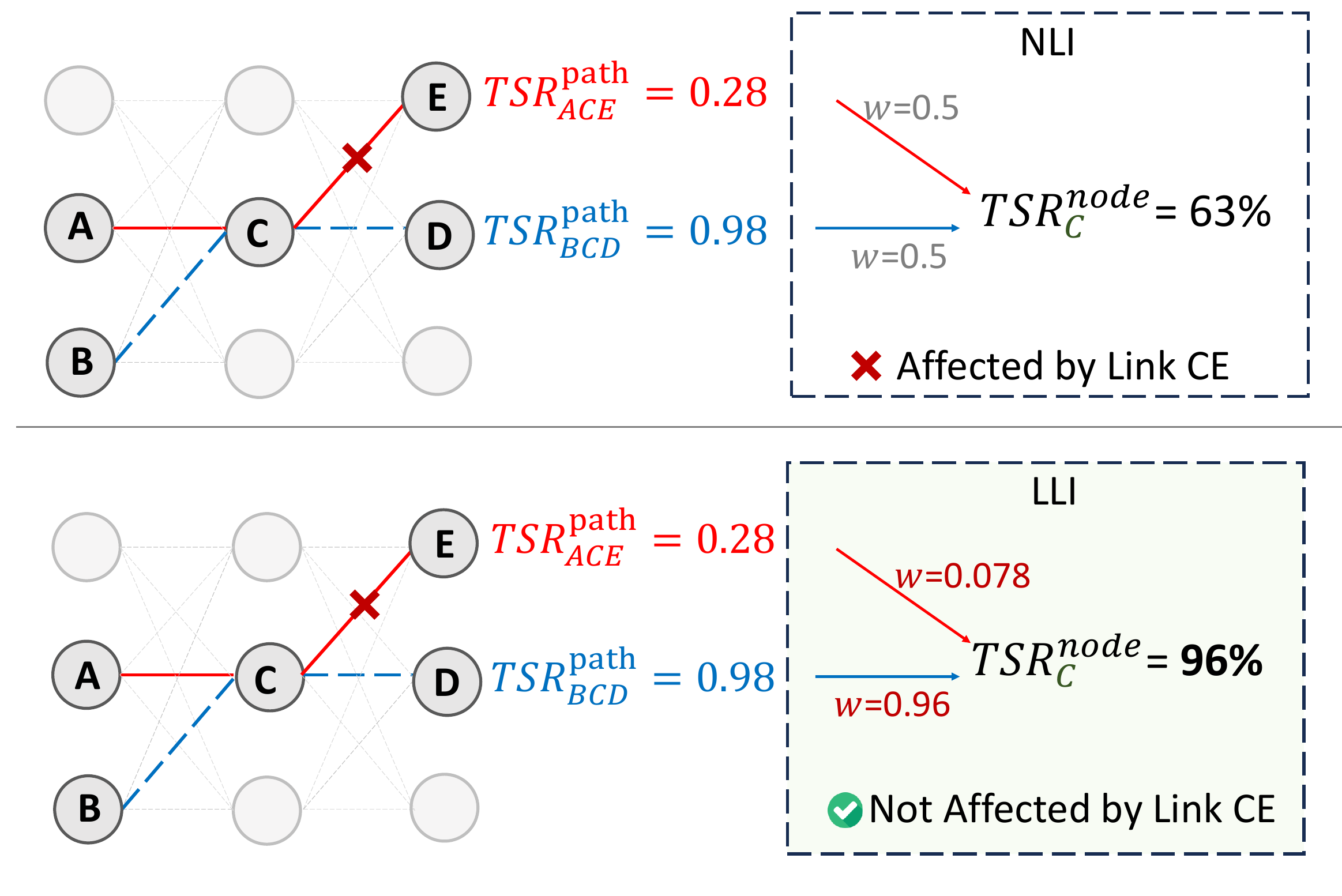}
	\vspace{-2mm}
	\caption{Mitigating error  propagation via the LLI algorithm. }
	\label{fig:case}
\end{figure}

As depicted in Fig.~\ref{fig:case}, only the link between $\mathcal{N}_C$ and $\mathcal{N}_E$ is configured to maliciously drop a certain fraction of packets, while all other links associated with $\mathcal{N}_C$ operate normally.
This inconsistency  makes it difficult to assign a $\text{TSR}^{\text{node}}_C$ that accurately captures the behavior of $\mathcal{N}_C$. As depicted in the top of Fig.\ref{fig:case}, the NLI algorithm chooses an inappropriate value for \(\text{TSR}^{\text{node}}_C\) to represent the behavior of \(\mathcal{N}_C\) may lead to incorrect inferences for other nodes. The NLI algorithm computes a value representing $\mathcal{N}_C$'s TSR that minimizes loss across paths $\mathcal{P}_{BCD}$ and $\mathcal{P}_{ACE}$; in the figure, this value is 63\%.  Consequently, all paths containing node $C$ are recomputed using this incorrect assignment, following the iterative logic of NLI optimization to ensure minimal global loss. This redistribution effect is referred to as \textit{error propagation}. In malicious-link identification, such propagation may cause the system to report suspicious paths that do not actually contain the true malicious link.

\subsection{Link-Level Inference and Attribution} \label{ILA}
To identify link-level malicious behavior, MixTom employs LLI to expose path observations that cannot be adequately explained by node-level forwarding performance. Specifically, LLI reweights path observations during node-level estimation by assigning greater influence to paths with higher measured TSRs, thereby biasing each node's estimated TSR toward its better-observed forwarding performance rather than allowing link-level degradation to dominate the estimate.

Based on the resulting node-level TSRs, LLI reconstructs the estimated TSR of each probing path and compares it with the corresponding measured TSR; paths exhibiting substantial discrepancies are marked as suspicious candidates for link-level anomalies. MixTom then decomposes these suspicious paths into individual links and combines the candidate links with known trusted links to construct more detailed probes (Line~19 of Algorithm~\ref{alg:MainLoop}).

\rev{ Under LLI, a substantial overestimation of the path TSR, where the reconstructed TSR exceeds the measured TSR, indicates that the path contains at least one malicious link, thereby triggering link-level attribution (Line~18).
As illustrated at the bottom of Fig.~\ref{fig:case}, LLI biases the TSR estimation of the shared node $\mathcal{N}_C$ toward reliable observations, such as $\mathcal{P}_{BCD}$, and prevents low-TSR paths, such as $\mathcal{P}_{ACE}$, from dominating the estimate. As a result, the estimated node-level TSR $cS^{\text{node}}_{C}$ remains close to 1. Moreover, $cS^{\text{node}}_{A}$ and $cS^{\text{node}}_{E}$ are also expected to remain close to 1 when no additional failures exist. In this case, the reconstructed success rate of path $\mathcal{P}_{ACE}$ becomes ${cS}^{\text{path}}_{ACE}\approx 1$, which sharply contradicts the measured value ${mS}^{\text{path}}_{ACE}=0.28$. }

The residual used in the LLI algorithm is defined as:
\begin{equation} \label{residual}
	\mathbf{r} = \sum_{i \in \mathbb{P}} ( mS^{\text{path}}_i )^w  \cdot \left| cS^{ \text{path}}_i- mS^{\text{path}}_i  \right|,
\end{equation}
where $w$ controls the weighting intensity. A larger $w$ assigns greater influence to paths with higher measured TSRs, causing the estimation to prefer node behaviors that are consistent with reliable path observations. Consequently, degradation confined to a particular link is less likely to reduce the estimated TSR of the entire node and instead appears as a discrepancy between the reconstructed and measured TSRs of the affected paths.




\subsection{Adaptive Node- and Link-Level Inference}\label{ANLIII}
NLI and LLI are designed to capture anomalous forwarding behaviors at different granularities. Therefore, MixTom must determine when the node-level explanation is sufficient and when finer-grained link-level inference is required. In particular, link-specific malicious behavior may cause NLI to incorrectly attribute localized degradation to entire nodes, resulting in false positives. To avoid such misattribution, ANLI retains the NLI result only when the observed path behaviors are sufficiently consistent with the node-level model; otherwise, it activates LLI for finer-grained attribution.

\begin{algorithm}[t]
	\caption{SwitchToLLI Function}
	\label{alg:SwitchToWLS}
	\begin{algorithmic}[1]
		\STATE \textbf{Input:} $cS^{\text{node}},\ mS^{\text{path}},\ T_{\text{malicious}}$
		\STATE \textbf{Output:} Boolean flag

		\STATE $\text{sus} \gets \emptyset$

\FOR{each path $i \in \mathbb{P}$}
    \STATE $cS^{\text{path}}_i \gets
    \prod_{j \in \mathbb{N}_i} cS^{\text{node}}_j$
    \STATE $X_i \sim
    \mathrm{Binomial}(F_i,cS^{\text{path}}_i)$
    \STATE $P_i \gets \Pr\!\left[X_i \leq R_i\right]$
    \IF{$P_i < T_{\text{malicious}}$}
        \STATE Add path $i$ to $\text{sus}$
    \ENDIF
\ENDFOR

		\IF{$\textsc{num}(\text{sus}) > 0$}
		\STATE \textbf{return True}
		\ELSE
		\STATE \textbf{return False}
		\ENDIF
	\end{algorithmic}
\end{algorithm}

The decision consists of two components: a statistical decision method (Algorithm~\ref{alg:SwitchToWLS}) and an adaptive threshold adjustment mechanism (Lines~7--13 of Algorithm~\ref{alg:MainLoop}). The former evaluates whether the discrepancy between the measured and reconstructed path TSRs is sufficiently large, while the latter dynamically adjusts the criterion for determining what constitutes a sufficiently large discrepancy.

For a probing path $\mathcal{P}_i$, NLI reconstructs its TSR, $cS_i^{\mathrm{path}}$, from the estimated TSRs of its constituent nodes. Suppose that $F_i$ probes are transmitted along $\mathcal{P}_i$ and $R_i$ probes are successfully returned. Under the node-level model, each probe is assumed to succeed independently with probability $cS_i^{\mathrm{path}}$. Accordingly, the number of successful transmissions is modeled as
\begin{equation}
X_i \sim \mathrm{Binomial}
\left(F_i,cS_i^{\mathrm{path}}\right).
\end{equation}

For each path whose measured TSR is lower than its reconstructed TSR, MixTom evaluates the corresponding lower-tail cumulative probability
\begin{align}
\Pr\!\left[X_i \leq R_i\right]
&=
\sum_{j=0}^{R_i}
\binom{F_i}{j}
\left(cS_i^{\mathrm{path}}\right)^j
\nonumber\\
&\quad\times
\left(1-cS_i^{\mathrm{path}}\right)^{F_i-j}.
\label{eq:switch_cdf}
\end{align}

A relatively large cumulative probability indicates that the observed degradation remains statistically plausible under the node-level estimate and can therefore be attributed to measurement variation. In contrast, a sufficiently small probability indicates that the observed path degradation is difficult to explain by the NLI model alone.

MixTom gradually increases the threshold $T_{\mathrm{malicious}}$ until a link-level anomaly is identified or the predefined upper bound is reached. If no path satisfies the criterion even at the upper bound, ANLI considers the current observations insufficient to support link-level attribution and
therefore retains the NLI result. As shown in Lines~7--13 of Algorithm~\ref{alg:MainLoop}, MixTom adaptively adjusts  $T_{\mathrm{malicious}}$ according to the observed inference results. A path is regarded as exhibiting a potential link-level anomaly when
\begin{equation}
\Pr\!\left[X_i \leq R_i\right]
<
T_{\mathrm{malicious}}.
\end{equation}
Increasing $T_{\mathrm{malicious}}$ increases the sensitivity of this test, allowing weaker inconsistencies between the reconstructed and measured path TSRs to trigger LLI.

\subsection{Algorithm Details} \label{codess}

To improve probing efficiency across multiple rounds, MixTom adaptively adjusts the probing frequency according to previous inference results. Nodes whose estimated TSRs are close to the decision threshold receive more probes to accelerate convergence, while nodes with consistently stable behaviors are assigned fewer probes to avoid unnecessary overhead. The resulting path-level probing frequency is determined by the probing requirements of its constituent nodes, subject to the manager's overall probing capacity.

MixTom also maintains suspicious links identified in previous rounds. During subsequent probing, paths containing these links are preferentially selected while still satisfying the MIS constraints. This allows the probing process to progressively focus on unresolved anomalies without sacrificing the observability guaranteed by the probing strategy.

\section{Security Analysis}

MixTom does not modify the forwarding behavior or cryptographic protocol of existing mix nodes. Therefore, it does not introduce additional in-network cryptographic functionalities. This section focuses on adversarial strategies that  target the probing and detection process of MixTom, including probe identification, intermittent attacks, and path manipulation.

\subsection{Probe Identification and Traffic-Pattern Leakage}

An adversary may attempt to distinguish probing packets from ordinary traffic and selectively forward probes while dropping real messages. MixTom constructs probes using the same packet format and forwarding procedure as ordinary mixnet traffic. Therefore, a compromised mix cannot identify a probe solely from its packet format or payload. Although colluding malicious mixes may share cryptographic information and recover additional routing information, knowledge of a forwarding path alone does not reveal whether an individual packet is a MixTom probe.

A stronger adversary may attempt to identify probing activities from traffic patterns. For example, if the adversary controls both the provider of a probing client and all mixes along a probing path, it may associate the client with the complete forwarding path and observe repeated transmissions over that path. Such observations may allow the adversary to statistically infer that the client participates in probing, even though individual probing packets remain cryptographically indistinguishable from ordinary packets.

Obtaining such complete visibility, however, requires the adversary to compromise and coordinate multiple entities along the same path. If the provider is malicious with probability $p_g$ and the fraction of malicious mixes in layer $l$ is $p_l$, then, under independent random path selection, the probability that a probing path is fully exposed is
\begin{equation}
P_{\mathrm{exposed}}
=
p_g \prod_{l=1}^{L} p_l .
\end{equation}
For equal malicious fractions $p$ across all layers, this becomes $P_{\mathrm{exposed}}=p_g p^L$. Thus, the probability decreases rapidly with the number of independently selected layers when the malicious fraction is limited.

MixTom further reduces traffic-pattern distinguishability by replacing existing cover messages with probing packets rather than injecting additional traffic. The probes for the same path can also be distributed across multiple manager-controlled clients and interleaved with other traffic, avoiding distinctive bursts from a single probing client. Consequently, identifying probing activities requires substantially stronger adversarial visibility than identifying an individual forwarding anomaly.

\subsection{Temporal Evasion Analysis}

An adversary may attempt to evade MixTom by alternating between benign and malicious forwarding behaviors. Such temporal variation introduces an inherent tradeoff between attack effectiveness and detectability: increasing either the packet-drop rate or the attack duration strengthens the adversarial impact, but also produces more pronounced anomalies in the observations. Conversely, reducing either factor to avoid detection necessarily weakens the effective attack.

Consider an adversary that drops packets at rate $p$ for a continuous interval of duration $t$, while each detection window has duration $T$.  If the attack interval overlaps two consecutive detection windows for durations $\tau_1$ and $\tau_2$, where $\tau_1+\tau_2=t$, the effective drop rates observed in the two windows are
\begin{equation}
    \hat{p}_1=p\frac{\tau_1}{T},
    \qquad
    \hat{p}_2=p\frac{\tau_2}{T}.
\end{equation}
Therefore, switching across window boundaries does not eliminate the anomalous evidence, but distributes it across adjacent observations. In particular,
\begin{equation}
    \max(\hat{p}_1,\hat{p}_2)
    \geq
    \frac{pt}{2T}.
\end{equation}
Hence, lowering the probability of detection requires reducing either the attack duration or the packet-drop rate, thereby limiting the effective impact of the attack.

MixTom further limits the impact of temporal changes through the different roles of NLI and LLI. NLI aggregates observations across probing rounds to obtain a more stable estimate of node-level behavior. In contrast, LLI performs fine-grained link-level attribution using additional probing within the current round and does not retain historical link states. This design avoids misleading link-level inference when short-lived malicious behaviors change over time. For example, during the additional probing in Line~19 of Algorithm~\ref{alg:MainLoop}, if $\mathcal{P}_{XYZ}$ is identified as  anomalous, related paths such as $\mathcal{P}_{XYB}$, $\mathcal{P}_{AYB}$, and $\mathcal{P}_{AYZ}$ are additionally probed. These paths replace only part of the original path while preserving the remaining structure, thereby providing contemporaneous evidence for fine-grained localization. Consequently, short-lived malicious behaviors may dilute the anomalous evidence accumulated during detection, thereby increasing detection latency or reducing detection accuracy, as shown by the Table~\ref{tab:dynamic-attack-performance} in the next section.

\subsection{Defending Re-encapsulation Attacks}

A malicious mix may attempt to redirect or re-encapsulate a probing packet so that it deviates from its designated path. However, the integrity protection provided by the Sphinx packet format prevents a malicious mix from arbitrarily modifying the remaining routing information while preserving valid downstream processing. Such manipulation therefore results in an unsuccessful delivery rather than a valid probe following an alternative path. Since MixTom evaluates the pre-selected probing path based on its end-to-end delivery outcome, the resulting failure remains observable and is incorporated into the subsequent inference process.

\subsection{Security Limitations}

MixTom detects malicious behaviors through their effects on path-level forwarding observations. Therefore, a compromised mix that behaves normally throughout the observation period is indistinguishable from an honest mix. Purely passive attacks that do not alter packet forwarding are also outside the detection scope of MixTom. In addition, although probing packets do not contain explicit identifiers, an adversary with sufficiently broad traffic visibility may attempt to infer probing activities from long-term traffic patterns. Such attacks require additional side information or extensive observation and are outside the packet-level indistinguishability assumption considered in
this work.

\section{Experimental Evaluation}
This section evaluates the performance of MixTom under varying attack intensities and types. It compares MixTom with the state-of-the-art non-intrusive method, SMRT, focusing on true positive rate and false positives.

\subsection{Experimental Overview}
\subsubsection{Experimental Setup}
The mixnet used for evaluation consists of 300 nodes organized into three layers, which is close to the scale of the real NYM network. This work assumes that at most one third of all nodes are adversarial, which is consistent with prior studies such as Miranda. We evaluate the performance of MixTom under different packet drop rates (DRs). In all experiments, the abnormality threshold $\mathbb{T}_{sr}$ is set to 0.95, and the LLI weight $w$ is set to 8. The threshold is used to identify abnormal transmission behavior rather than to determine the underlying cause of the degradation. Accordingly, a node is regarded as anomalous once its inferred TSR falls below $\mathbb{T}_{sr}$, regardless of whether the degradation results from benign network instability or active packet dropping. The experiment is implemented in a discrete-event Python simulator. Each experiment is repeated 10 times to ensure statistical reliability.

In the comparative evaluation, MixTom uses a configuration with a probing frequency of 100 for each path. SMRT uses 30 rounds as the epoch size, $N-L+1$ as the number of probing paths, 10 as the size of extended probing, and $K_{s}$ as the detection threshold. When a path experiences a packet drop, it probes all the nodes of it by selecting 10 related paths. If a node's score falls below $-K_{s}$, it is reported as malicious. The SMRT method evaluates effectiveness using $K_s$ values of 10, 20, and 30, which fall within the reasonable range reported in the original work.

\begin{figure*}[t]
    \centering
    \subfloat[Node-level attacks: Number of False Positives.]{%
        \includegraphics[width=0.32\textwidth]{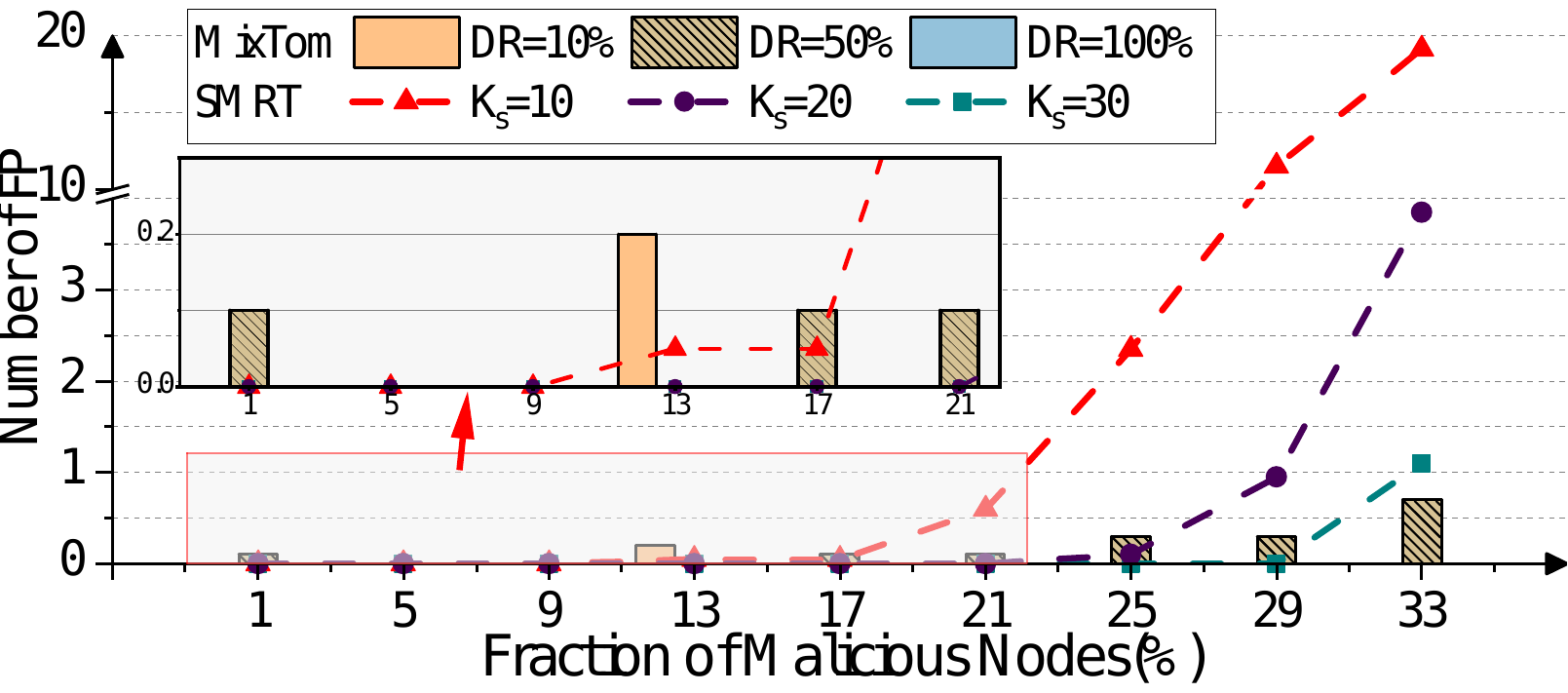}%
        \label{fig:at1-1}
    }
    \hfill
    \subfloat[Link-targeted attacks: True Positive Rate.]{%
        \includegraphics[width=0.32\textwidth]{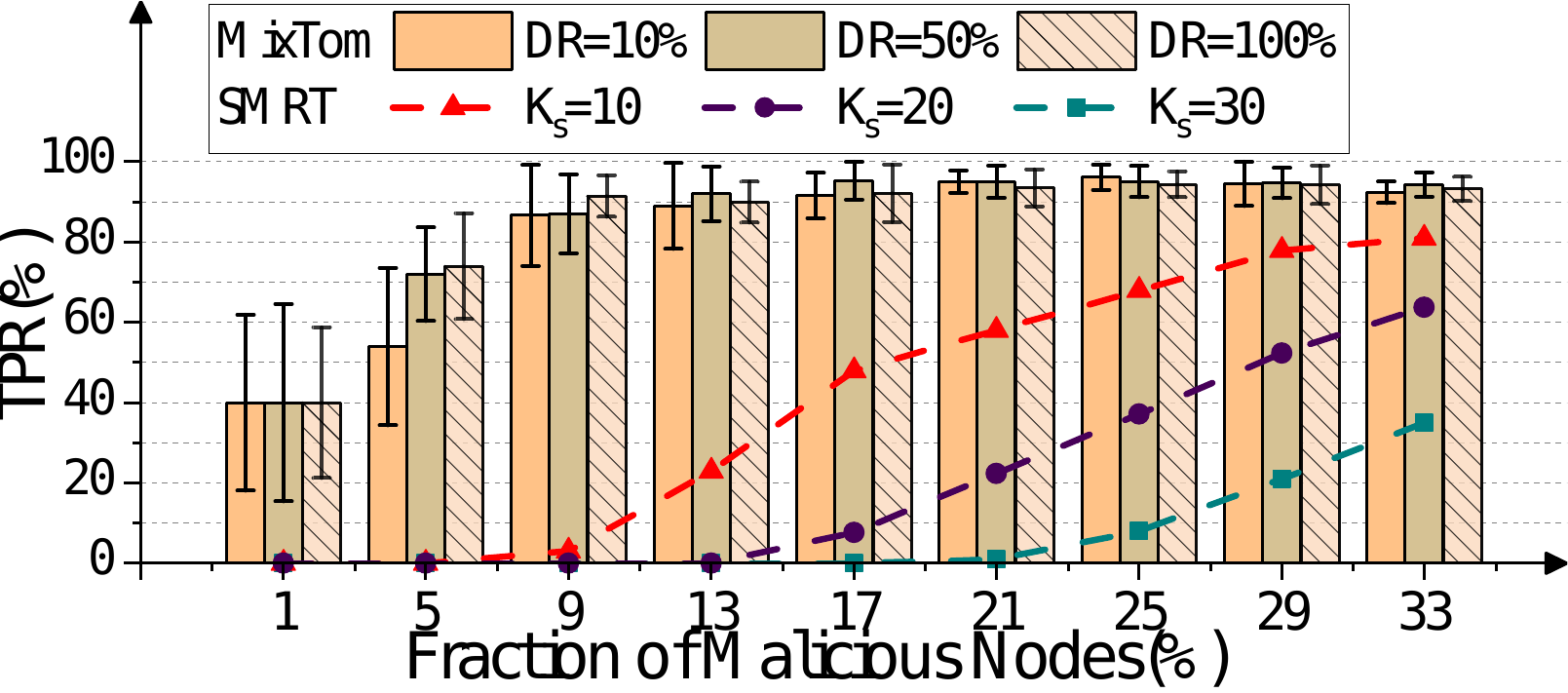}%
        \label{fig:at2-1}
    }
    \hfill
    \subfloat[Link-targeted attacks: Detection Rounds.]{%
        \includegraphics[width=0.32\textwidth]{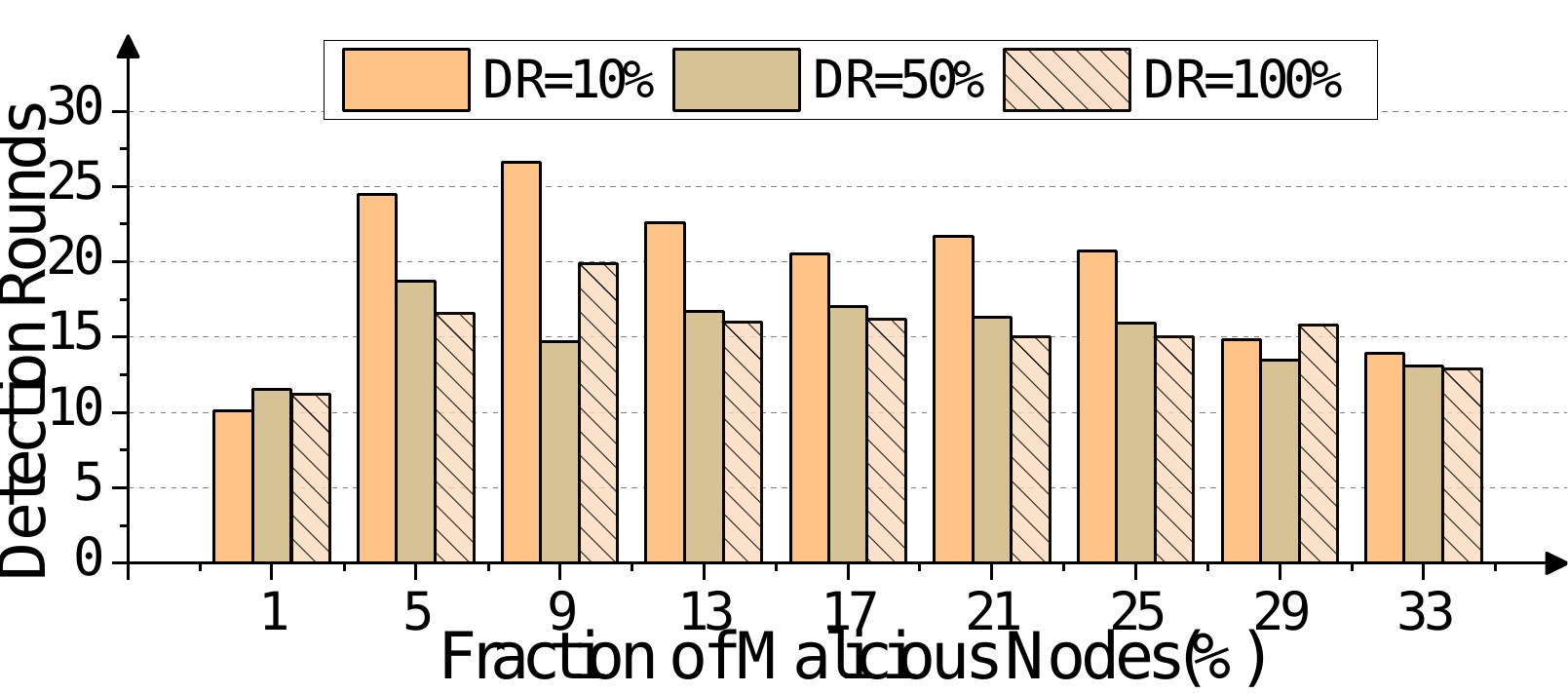}%
        \label{fig:at2-6}
    }

    \caption{Performance of MixTom and SMRT under node-level and link-targeted attacks.}
    \label{fig:AT1_AT2_ns}
\end{figure*}

\subsubsection{Experimental Goals}

The experiments aim to evaluate MixTom from two perspectives: detection accuracy and deployment cost. A detailed comparative evaluation is conducted between MixTom and SMRT~\cite{9900221}, as both are designed to operate without modifying the behavior of existing mix nodes. To demonstrate the stability of MixTom, the 95\% confidence intervals of its performance metrics are also reported. In addition, MixTom is evaluated under network noise, temporal evasion attacks, and probing strategies without MIS to further assess its robustness and validate the effectiveness of the proposed design.


\subsubsection{Evaluation Metrics}

To evaluate the performance of MixTom, three metrics are employed: true positive rate (TPR), false positive number (FPN), and number of detection rounds. The TPR measures the proportion of actual malicious nodes that are correctly identified by MixTom. The FPN quantifies how many benign nodes, those that are neither attackers nor victims, are mistakenly classified as malicious.  It is important to note that under link-level attacks, the attacker and the victim are indistinguishable, as the attacker can arbitrarily manipulate the observed evidence. Therefore detections involving the attacked node are not counted as FPNs. MixTom operates as a multi-round detection mechanism. The NDR thus indicates the time needed to complete a full detection cycle.

\subsection{Performance under Different Attack Types}

This part evaluates the performance of MixTom and SMRT under different attack types, where the drop rate (DR) of malicious nodes is set to 10\%, 50\%, or 100\% of the packets passing through them.
 For clarity of presentation, performance metrics in which the two methods behave similarly are not plotted; instead, they are described directly in the main text.

\subsubsection{Detection of Node-level Attacks}

In this experiment, up to one-third of the nodes are randomly selected as node-level attackers and distributed across all layers. Since both methods detect all malicious nodes, Fig.~\ref{fig:at1-1} focuses on their false positive numbers (FPNs). MixTom maintains an FPN below 0.7 even when 33\% of the nodes are malicious, whereas SMRT reaches approximately 20 for $K_s=10$ and remains above 1.1 for $K_s=30$.

The false positives arise from different mechanisms. In MixTom, finite-sample deviations in path measurements may propagate through joint tomography and be partially absorbed by benign nodes, occasionally causing misclassification. In contrast, SMRT accumulates anomalous path evidence through node reputation scores; consequently, benign nodes may receive excessive penalties while some malicious nodes remain insufficiently penalized. This effect is more pronounced for aggressive settings such as $K_s=10$, explaining its substantially higher FPN.

MixTom also terminates according to inference convergence. It requires at most 13 rounds and usually fewer than 10 rounds when the drop rate is below 100\% and the malicious-node fraction is below 25\%, whereas SMRT always uses a fixed epoch of 30 rounds. Thus, MixTom avoids unnecessary probing once the inference has stabilized.

\subsubsection{Detection of Link-targeted Attacks}

\begin{figure*}[t]
    \centering
    \subfloat[True Positive Rate.]{%
        \includegraphics[width=0.32\textwidth]{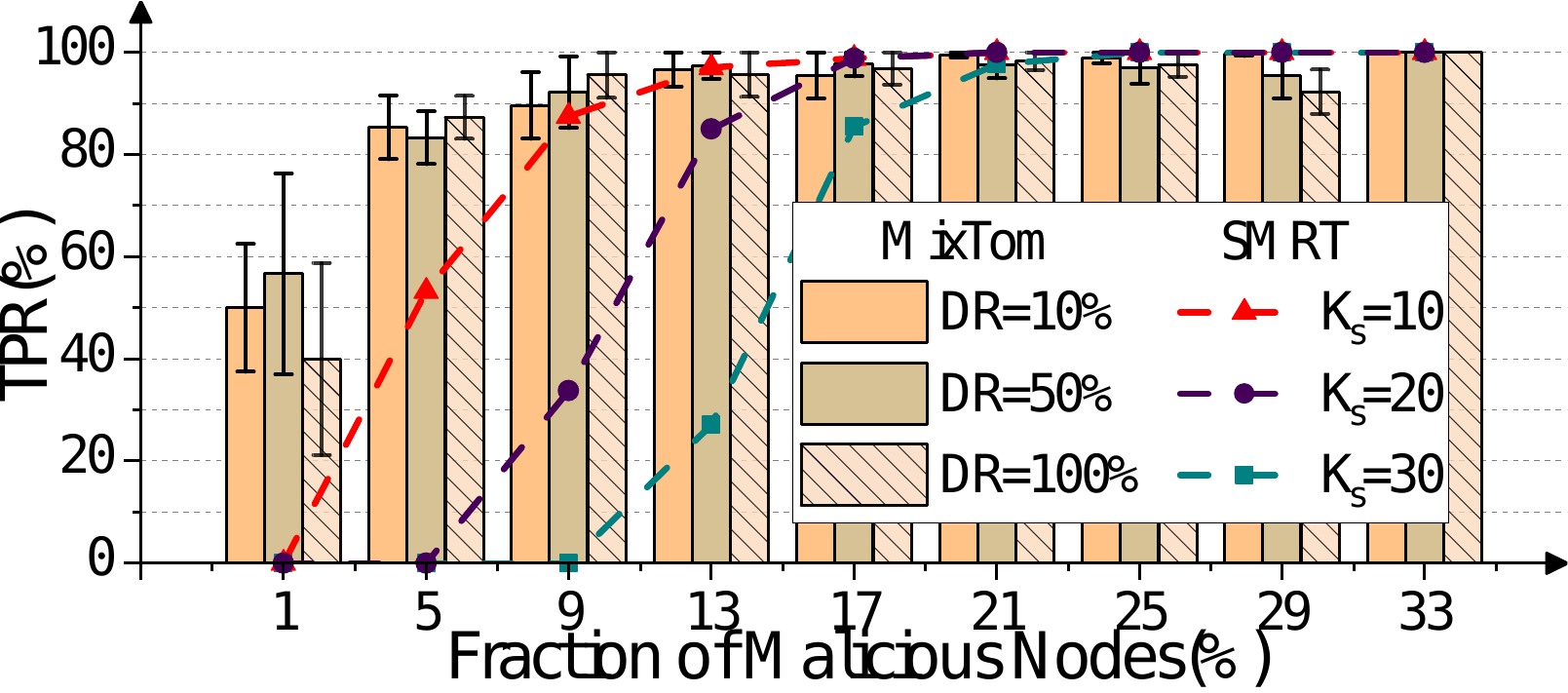}%
        \label{fig:at3-1}
    }
    \hfill
    \subfloat[Number of False Positives.]{%
        \includegraphics[width=0.32\textwidth]{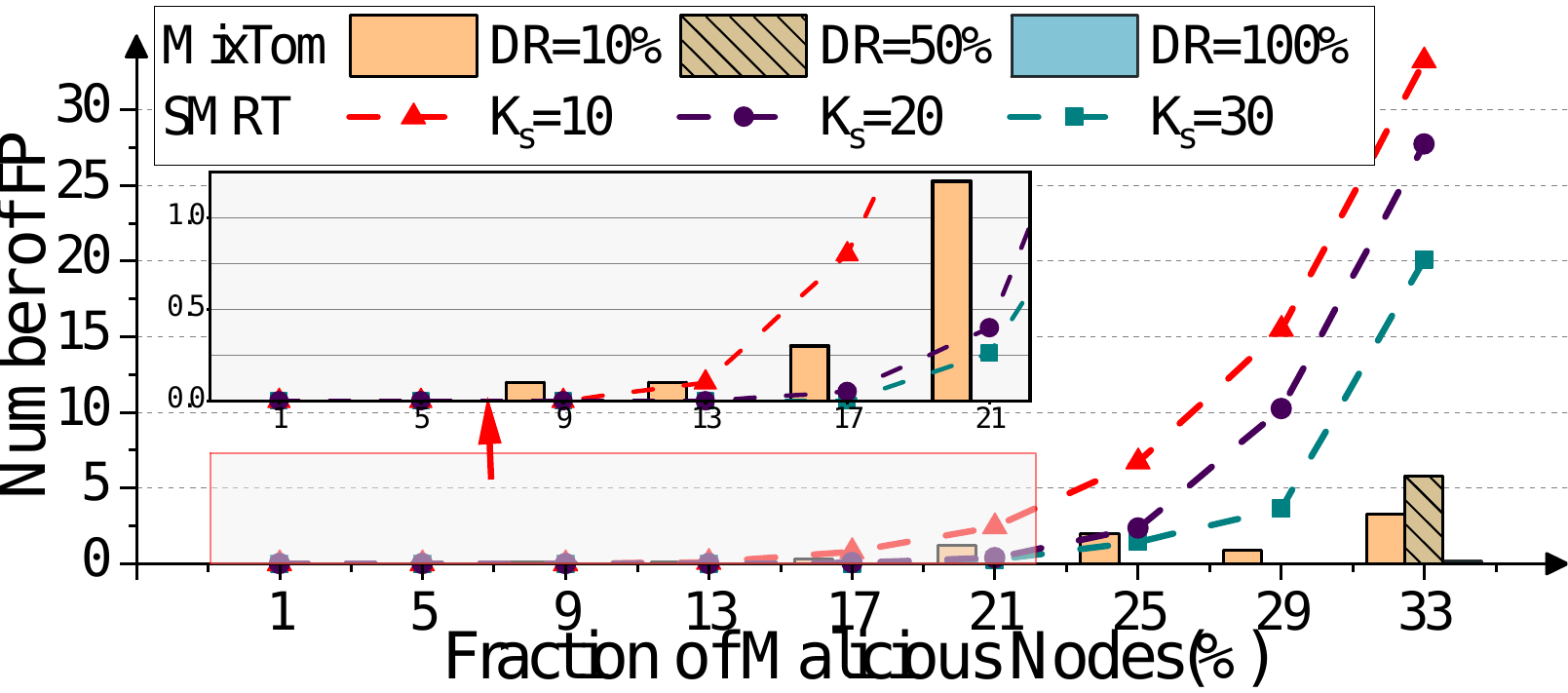}%
        \label{fig:at3-2}
    }
    \hfill
    \subfloat[Number of Detection Rounds.]{%
        \includegraphics[width=0.32\textwidth]{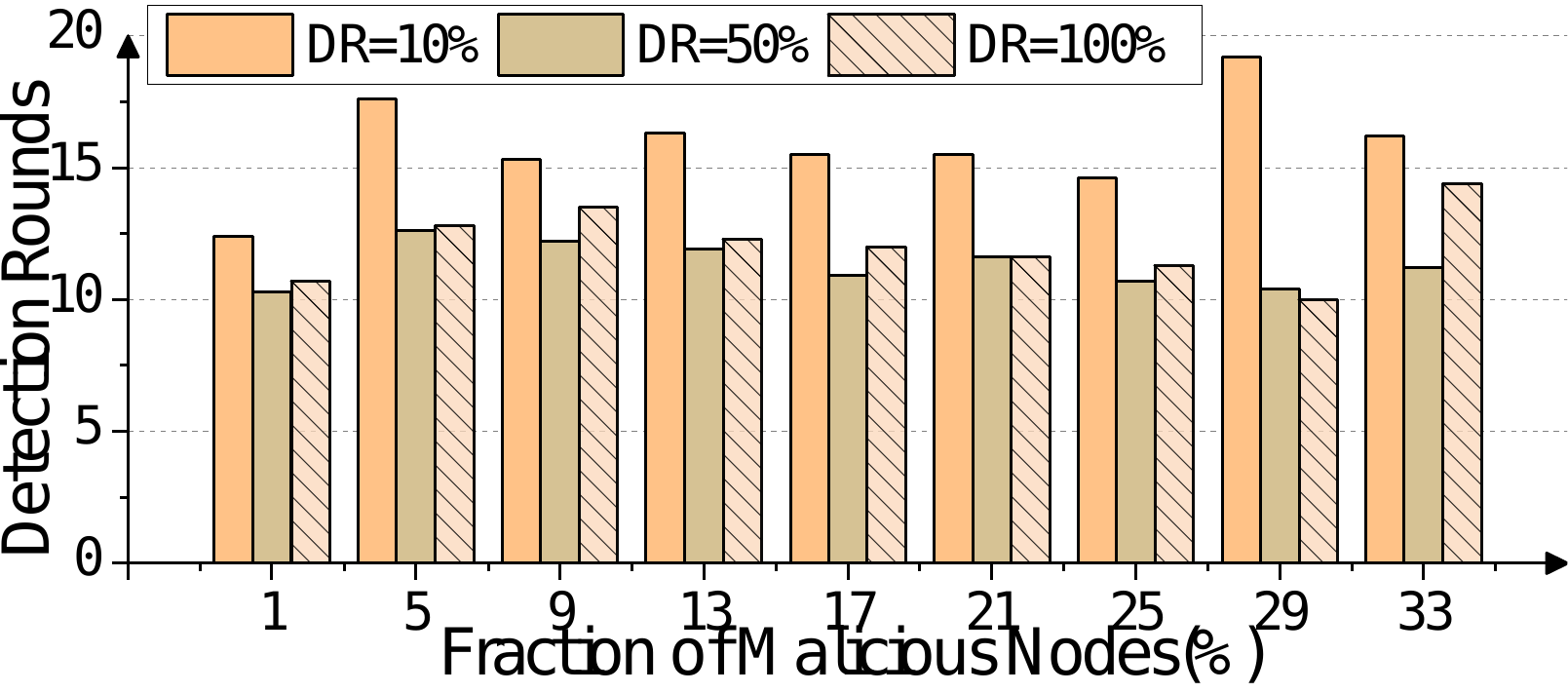}%
        \label{fig:at3-3}
    }

    \caption{Performance of MixTom and SMRT under collusion attacks.}
    \label{fig:AT3_ns}
\end{figure*}

In this experiment, up to one-third of the nodes launch link-targeted attacks. For each malicious node, up to half as many adjacent links as the total number of malicious nodes are selected as attack targets.

As shown in Fig.~\ref{fig:at2-1}, MixTom achieves a TPR above 40\% with only 1\% malicious nodes and exceeds 94\% as the malicious-node fraction increases. In contrast, SMRT detects fewer than 80\% of the malicious nodes even at a 33\% malicious-node fraction and performs poorly when attacks are sparse. No false positives are observed for either method.

The performance gap mainly results from the sparsity of link-targeted attacks. Unlike node-level dropping, which affects all paths traversing a malicious node, link-targeted dropping influences only a subset of  adjacent links and therefore produces weaker and more localized evidence. SMRT performs best with the more sensitive setting $K_s=10$ in this scenario, yet this setting remains insufficient to reliably capture sparse anomalies. In contrast, once MixTom identifies suspicious link behavior, it concentrates subsequent probing on the corresponding components, allowing anomalous evidence to accumulate more rapidly and resulting in both a higher initial TPR and faster TPR growth.

As shown in Fig.~\ref{fig:at2-6}, MixTom requires at most 26 rounds when 9\% of the nodes are malicious and typically fewer than 20 rounds otherwise. The additional rounds arise from its refinement process, which continues probing suspicious links until no anomaly is observed.

\begin{figure*}[t]
    \centering

    \subfloat[Malicious cascade attacks.]{%
        \includegraphics[width=0.32\textwidth]{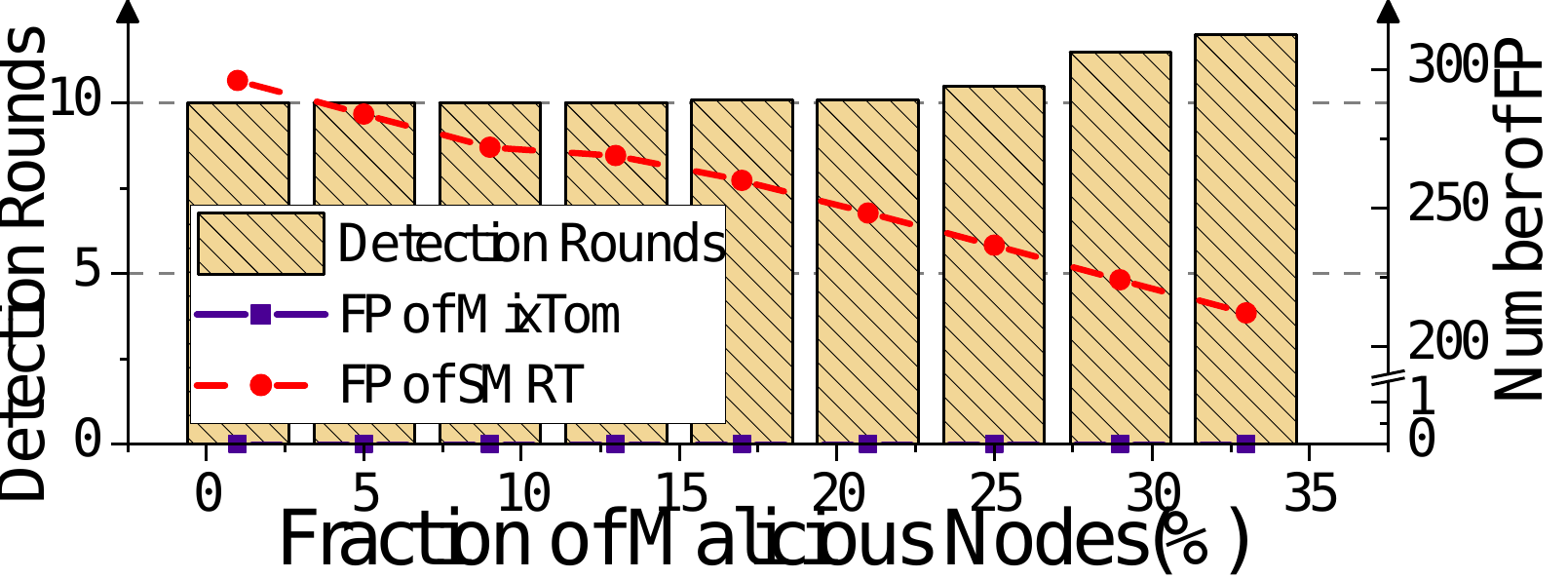}%
        \label{fig:AT5_ns}
    }
    \hfill
    \subfloat[Mixed attacks: True Positive Rate.]{%
        \includegraphics[width=0.32\textwidth]{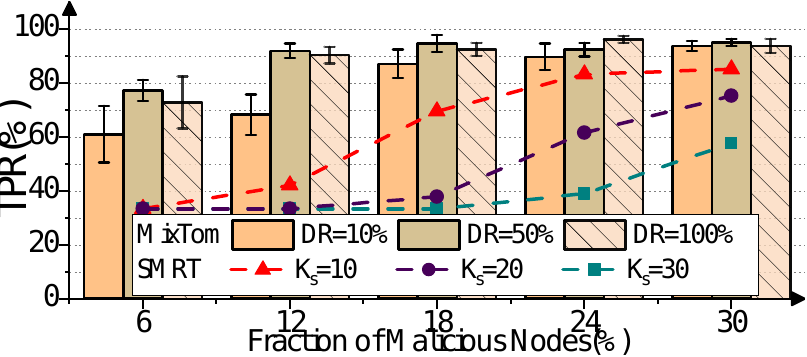}%
        \label{fig:at4-1}
    }
    \hfill
    \subfloat[Mixed attacks: Number of Detection Rounds.]{%
        \includegraphics[width=0.32\textwidth]{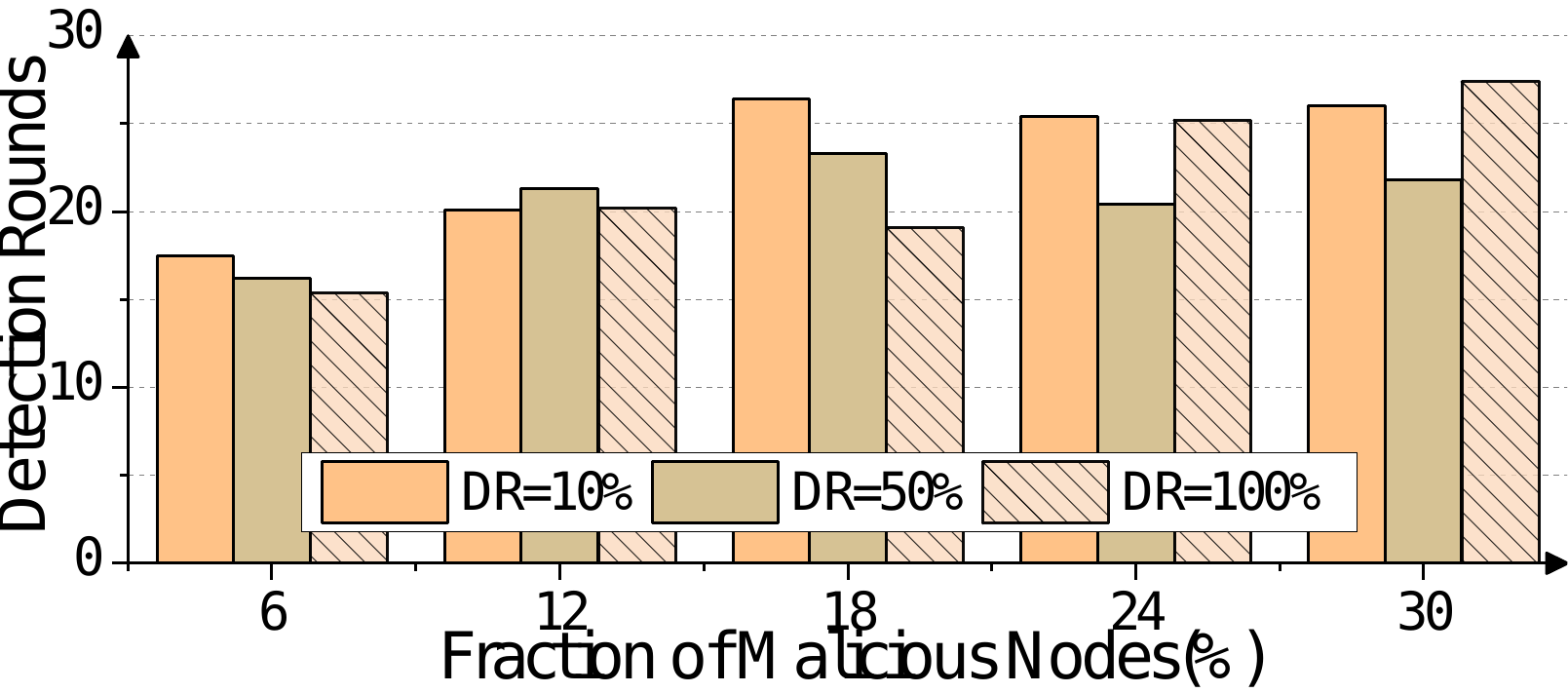}%
        \label{fig:at4-2}
    }

    \caption{Performance of MixTom and SMRT under malicious cascade and mixed attacks.}
    \label{fig:AT4_AT5_ns}
\end{figure*}

\subsubsection{Detection of Collusion Attacks}

In this experiment, malicious nodes are placed in the first and third layers, while victim nodes are located in the second layer. The malicious nodes collaboratively target an equal number of victim nodes, forming fully collusive attacks.

As shown in Fig.~\ref{fig:at3-1}, MixTom detects more than 40\% of malicious nodes at a malicious-node fraction of only 1\%, and its TPR exceeds 90\% at 9\%. SMRT again requires a highly sensitive setting, yet even with $K_s=10$, its TPR remains 10--40 percentage points lower than that of MixTom. Similar to link-targeted attacks, the anomalous evidence is distributed over only part of the affected paths; therefore, a fixed decision threshold makes SMRT difficult to trigger reliably when the number of malicious nodes is small.

The difference is more pronounced in false positives. As shown in Fig.~\ref{fig:at3-2}, MixTom produces at most five FPs, whereas SMRT reaches 20--35 in the worst cases. In collusive attacks, the impact on a victim is jointly generated by multiple malicious nodes, so the anomalous evidence is distributed among different attackers rather than causing one attacker's reputation to decrease rapidly. This violates the attribution pattern assumed by SMRT and can shift suspicion toward benign nodes. MixTom instead jointly analyzes the cross-path observations and is therefore less affected by this distributed attack pattern. As shown in Fig.~\ref{fig:at3-3}, MixTom completes detection within 20 rounds under all evaluated malicious-node fractions and packet-drop rates.

\subsubsection{Detection of Malicious Cascade Attacks}

Fig.~\ref{fig:AT5_ns} evaluates MixTom under malicious cascade attacks, where malicious nodes preserve traffic involving colluding malicious nodes while dropping packets associated with benign nodes. Both methods detect all malicious nodes, and therefore the TPR curves are omitted.

MixTom maintains zero false positives in all evaluated settings and completes detection within 13 rounds. In contrast, cascade attacks cause SMRT to report nearly all nodes as faulty. This failure arises because the attack contaminates a large number of paths involving benign nodes, causing their reputation scores to decrease rapidly together with those of malicious nodes. Although a more fine-grained decision could potentially be obtained by modeling the distribution of reputation scores, a fixed reputation-based rule remains difficult to calibrate consistently across heterogeneous attack patterns. MixTom avoids this cascading misattribution by jointly analyzing cross-path observations.

\subsubsection{Detection of Mixed Attacks}

This experiment evaluates MixTom under mixed attacks by combining the first three attack types, with each type accounting for one third of the malicious nodes.

As shown in Fig.~\ref{fig:at4-1}, MixTom consistently achieves a higher TPR than SMRT. Even when only 6\% of the nodes are malicious, MixTom detects more than 60\% of them, while SMRT remains 10--20 percentage points lower. MixTom introduces no false positives in the evaluated settings, whereas SMRT produces approximately 0.1 false positives on average when the malicious-node fraction approaches 30\%. Overall, the performance of both methods follows the trends observed under the individual attack models, indicating that the adaptive switching  criterion of ANLI remains stable when heterogeneous attacks coexist.

As shown in Fig.~\ref{fig:at4-2}, mixed attacks increase the number of rounds required for detection. MixTom nevertheless converges within 25 rounds in most cases, with only a few challenging settings requiring up to 27 rounds.

\begin{table*}[ht!]
\caption{Performance under different experimental environments and malicious node fractions (MF)}
\label{tab:environment-performance}
\centering
\small

\renewcommand{\arraystretch}{1.5}
\setlength{\tabcolsep}{4pt}
\renewcommand\cellalign{cc}
\renewcommand\theadalign{cc}

\begin{threeparttable}

\begin{tabularx}{\textwidth}{
>{\centering\arraybackslash}p{3.7cm}|
*{3}{>{\centering\arraybackslash}X}|
*{3}{>{\centering\arraybackslash}X}|
*{3}{>{\centering\arraybackslash}X}}
\hline
\multirow{2}{*}{\textbf{Environment}} &
\multicolumn{3}{c|}{\textbf{MF = 6\%}} &
\multicolumn{3}{c|}{\textbf{MF = 18\%}} &
\multicolumn{3}{c}{\textbf{MF = 30\%}} \\
\cline{2-10}
&
\textbf{TPR} &
\makecell[c]{\textbf{Rounds}} &
\makecell[c]{\textbf{FPN}} &
\textbf{TPR} &
\makecell[c]{\textbf{Rounds}} &
\makecell[c]{\textbf{FPN}} &
\textbf{TPR} &
\makecell[c]{\textbf{Rounds}} &
\makecell[c]{\textbf{FPN}} \\
\hline

Standard
& 70.19\% & 16.37 & 0.000
& 91.36\% & 22.93 & 0.000
& 94.15\% & 25.17 & 0.000 \\

Known benign nodes
& 69.44\% & 16.47 & 0.000
& 91.36\% & 22.83 & 0.000
& 94.15\% & 24.90 & 0.000 \\

With network noise
& 71.30\% & 15.90 & 0.067
& 89.14\% & 23.23 & 0.000
& 93.81\% & 27.77 & 0.000 \\

Random paths $0.5\times$
& 44.81\% & 15.83 & 0.000
& 62.78\% & 32.97 & 0.000
& 78.59\% & 49.37 & 0.067 \\

Random paths $1\times$
& 66.30\% & 15.50 & 0.000
& 87.59\% & 24.90 & 0.000
& 93.07\% & 27.73 & 0.000 \\

Random paths $1.5\times$
& 81.61\% & 16.30 & 0.000
& 93.15\% & 20.03 & 0.000
& 94.56\% & 21.63 & 0.000 \\
\hline
\end{tabularx}

\end{threeparttable}
\end{table*}

\subsubsection{Summary}
One key advantage of MixTom is that it does not rely on carefully tuned attack-specific hyperparameters to achieve effective detection. In the previous experiments, SMRT achieves its best performance with different values of $K_s$ under different attack models: $K_s=30$ for node-level attacks, $K_s=10$ for link-targeted attacks, and $K_s=20$ for collusion attacks. Other parameter settings consistently result in either reduced TPR or increased FPN, while SMRT is unable to handle cascade attacks. These results indicate that the effectiveness of SMRT is sensitive to the choice of $K_s$ and varies across attack scenarios. In practice, however, attack types and intensities may change over time, making it difficult to determine a single parameter configuration that remains effective across different conditions. In contrast, MixTom directly quantifies forwarding behavior using TSR at different inference granularities and evaluates the inferred results against a common attack-independent performance threshold $\mathbb{T}_{sr}$. This allows MixTom to maintain stable detection performance across different attack scenarios without attack-specific parameter tuning.

\subsection{Ablation and Robustness Analysis}

We further evaluate the contribution of key components of MixTom and its robustness under different deployment conditions. Experiments are conducted with malicious-node fractions (MFs) of 6\%, 18\%, and 30\%. Results under packet-drop rates of 10\%, 50\%, and 100\% are averaged for clarity. The evaluated settings include standard MixTom, MixTom with known benign reference nodes, MixTom under benign network noise, and random path selection using $0.5\times$, $1\times$, and $1.5\times$ the number of paths selected by MIS. The benign loss model is derived from RIPE Atlas~\cite{staff2015ripe} statistics, where approximately 80\% of links exhibit no loss, 18\% have loss rates below 1\%, and the remaining links have loss rates between 1\% and 3\%.

As shown in
Table~\ref{tab:environment-performance},  providing known benign nodes has little impact on either the detection rate or the number of rounds, indicating that practical detection does not strongly depend on such reference information. Benign network noise also causes only limited degradation: the detection rates remain close to the standard setting across all MFs, while false positives remain negligible. These results demonstrate that MixTom remains stable under more realistic environments.

The random-path experiments provide evidence for the effectiveness of both MIS and ANLI. Specifically, the results show that MIS improves probing efficiency, while ANLI independently enhances inference accuracy.

First, compared with random path selection, MIS achieves a better tradeoff between detection accuracy and probing cost. At MF=6\%, where malicious evidence is sparse, path coverage has a pronounced impact: the detection rate increases from 44.81\% with $0.5\times$ random paths to 66.30\% with $1\times$ and 81.61\% with $1.5\times$, whereas standard MixTom achieves 70.19\% using only the $1\times$ MIS budget. As MF increases, anomalous behaviors affect more paths and the benefit of additional random coverage becomes less significant. At MF=30\%, standard MixTom achieves 94.15\%, which is close to the 94.56\% obtained using $1.5\times$ random paths despite requiring fewer probing paths. Moreover, insufficient random coverage requires substantially more detection rounds and begins to introduce false positives. These results show that MIS preserves useful observability more efficiently, particularly when malicious behaviors are sparse.

Second, the results also demonstrate the effectiveness of ANLI independently of MIS. When MixTom and SMRT operate on the same randomly selected probing paths, MixTom still achieves a higher detection rate,  indicating that its performance advantage cannot be attributed solely to the MIS path-construction strategy. Instead, ANLI provides additional improvements through more effective attribution of anomalous path observations.

\begin{table*}[ht!]
\caption{Performance under dynamic malicious behaviors with different attack switching intervals and malicious node fractions (MF)}
\label{tab:dynamic-attack-performance}
\centering
\small

\renewcommand{\arraystretch}{1.5}
\setlength{\tabcolsep}{4pt}
\renewcommand\cellalign{cc}
\renewcommand\theadalign{cc}

\begin{threeparttable}

\begin{tabularx}{\textwidth}{
>{\centering\arraybackslash}p{3.7cm}|
*{3}{>{\centering\arraybackslash}X}|
*{3}{>{\centering\arraybackslash}X}|
*{3}{>{\centering\arraybackslash}X}}
\hline
\multirow{2}{*}{\makecell[c]{\textbf{Attack Switching} \textbf{Interval}}} &
\multicolumn{3}{c|}{\textbf{MF = 6\%}} &
\multicolumn{3}{c|}{\textbf{MF = 18\%}} &
\multicolumn{3}{c}{\textbf{MF = 30\%}} \\
\cline{2-10}
&
\textbf{TPR} &
\makecell[c]{\textbf{Rounds}} &
\makecell[c]{\textbf{FPN}} &
\textbf{TPR} &
\makecell[c]{\textbf{Rounds}} &
\makecell[c]{\textbf{FPN}} &
\textbf{TPR} &
\makecell[c]{\textbf{Rounds}} &
\makecell[c]{\textbf{FPN}} \\
\hline

$T_r/3$
& 57.04\% & 18.20 & 0.00
& 86.36\% & 25.07 & 0.00
& 92.19\% & 27.87 & 0.00 \\

$T_r$
& 55.74\% & 21.60 & 0.00
& 86.05\% & 28.53 & 0.07
& 94.07\% & 27.33 & 0.10 \\

$2T_r$
& 50.74\% & 18.47 & 0.00
& 86.42\% & 32.80 & 0.07
& 91.89\% & 37.37 & 0.07 \\

\hline
\end{tabularx}

\begin{tablenotes}
\footnotesize
\item $T_r$ denotes the duration of one probing round.
\end{tablenotes}

\end{threeparttable}
\end{table*}

Table~\ref{tab:dynamic-attack-performance} evaluates MixTom under temporal evasion attacks. Each malicious node selects a random initial phase and alternates between malicious and benign forwarding with a 50\% duty cycle. The switching interval is set to $T_r/3$, $T_r$, and $2T_r$, representing frequent, moderate, and slow behavioral changes, respectively, where $T_r$ denotes the duration of one probing round. Node-level attackers remain static in this
experiment, since node-level dropping primarily models persistent node failures rather than selective adversarial behavior.

Compared with static attacks, dynamic behaviors reduce the TPR of MixTom by approximately 2--20\%. This degradation mainly stems from the lower effective attack density within each probing round, as only a subset of malicious nodes may be actively dropping packets at a given time, thereby reducing the amount of anomalous evidence available for attribution. When the malicious-node fraction reaches 30\%, however, even half of the malicious nodes being active corresponds to an effective malicious fraction of approximately 15\%, allowing MixTom to maintain a high TPR.

Despite this degradation, MixTom under dynamic attacks still achieves higher average detection performance than SMRT under the more favorable static-attack setting, while maintaining a low false-positive number. Dynamic behaviors additionally require approximately 2--10 more detection rounds because previously inferred link states become less reliable after attack switching and must be repeatedly revalidated. Therefore, rapidly changing attacks primarily increase detection latency and moderately degrade accuracy rather than causing complete detection failure.

\subsection{Overhead of MixTom}

MixTom introduces limited probing overhead. Let $F$ denote the number of probes assigned to each probing path. Since MIS selects $N-L+1$ probing paths, a detection round requires a total of $F(N-L+1)$ probing packets. Given a round duration of $T_r$, the corresponding aggregate probing rate is
\begin{equation}
    \lambda_{\mathrm{probe}}
    =
    \frac{F(N-L+1)}{T_r}.
\end{equation} For example, with $N=300$, $L=3$, $F=100$, and $T_r=120$~s, MixTom requires approximately 248 probing packets per second in aggregate.

These probes can be distributed across multiple manager-controlled clients and temporally interleaved with ordinary traffic. Moreover, MixTom implements probing by replacing a subset of existing cover messages rather than injecting additional packets. Therefore, assuming comparable packet sizes, probing does not increase the overall packet volume,  but instead consumes a portion of the cover-traffic budget.

\begin{figure}[t]
	\centering
	\includegraphics[width=\columnwidth]{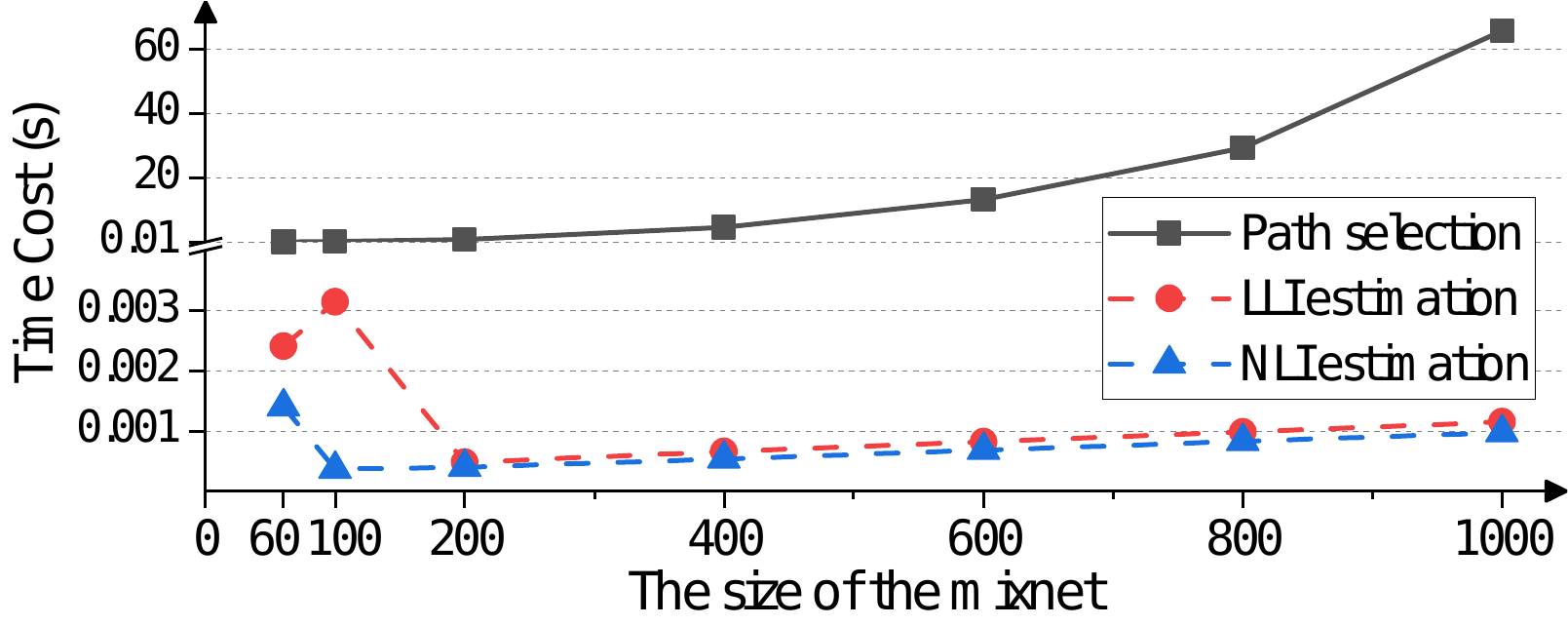}
	\vspace{-2mm}
	\caption{Time cost of MixTom under different network sizes, including MIS-based path generation and a single execution of the NLI/LLI algorithm. }
	\label{fig:timecost}
\end{figure}

The computational overhead is also modest. As shown in Fig.~\ref{fig:timecost}, a single NLI or LLI execution typically requires less than 0.005~s. For network sizes between 200 and 400 nodes, MIS path construction takes approximately 0.03--2~s. Since path construction is performed offline or only when the probing configuration is updated, its computational cost is small compared with the duration of a probing round.

\section{Conclusion}

This paper presents MixTom, a non-intrusive framework for identifying malicious forwarding behaviors in layered mixnets. The fundamental observability of path-level measurements is first characterized, and a theoretical bound on the probing information required for node-level inference is established. Based on this result, MIS constructs a minimum  information-preserving probing set while maintaining practical estimation stability. ANLI is further developed to adaptively perform node- and link-level inference for heterogeneous malicious behaviors without  requiring attack-specific parameter tuning.

Experimental results demonstrate that MixTom maintains stable detection performance across multiple individual and mixed attack scenarios. With only 5\%--6\% of nodes being malicious, MixTom detects approximately 60\%--100\% of malicious nodes across different attack scenarios while producing almost no false-positive nodes. Moreover, in a 300-node network, the computation and probing-path construction required for each round complete within 1 seconds. The robustness and ablation results further show that MixTom remains effective under benign network noise and that the observability-guided MIS provides more informative probing than random path selection under a comparable probing budget.

\bibliographystyle{IEEEtran}
\bibliography{sample-base}

\end{document}